\documentclass[lettersize,journal]{IEEEtran}
\usepackage{amsmath,amsfonts}
\usepackage{algorithm}
\usepackage{algorithmic}
\usepackage{array}
\usepackage[caption=false,font=normalsize,labelfont=sf,textfont=sf]{subfig}
\usepackage{textcomp}
\usepackage{stfloats}
\usepackage{url}
\usepackage{verbatim}
\usepackage{graphicx}
\usepackage{cite}
\usepackage{color}
\begin{document}

\title{Measurement-Efficient Three-Step Calibration for Beam Misalignment Induced by Installation Errors in Intelligent Reflecting Surfaces}

\author{
    Ryuto~Kamikawana,~\IEEEmembership{Graduate Student Member,~IEEE,}
    Hiroaki~Hashida,~\IEEEmembership{Member,~IEEE,}\\
    Yuichi~Kawamoto,~\IEEEmembership{Senior Member,~IEEE,}
    Nei~Kato,~\IEEEmembership{Fellow,~IEEE,}
    Shuto~Fukue,~\IEEEmembership{Member,~IEEE}
    Kenta~Ito,~\IEEEmembership{Member,~IEEE}
    Hiromi~Matsuno,
    Yoshiaki~Amano
\thanks{R. Kamikawana, H. Hashida, Y. Kawamoto, and N. Kato are with the Graduate School of Information Sciences (GSIS), Tohoku University, Sendai 980-8579, Japan, and H. Hashida is with the Frontier Research Institute
for Interdisciplinary Sciences, Tohoku University, Sendai, Japan, 
E-mail: kamikawana.ryuto.s2@dc.tohoku.ac.jp, \{hiroaki.hashida.d6, yuichi.kawamoto.d4, nei.kato.d3\}@tohoku.ac.jp.}

\thanks{S. Fukue, K. Ito, H. Matsuno, and Y. Amano are with KDDI Research, Inc., Fujimino-shi, Japan.
E-mail: \{sh-fukue, ea-itou, hr-matsuno, yo-amano\}@kddi.com.}
}

\markboth{IEEE Internet of Things Journal}%
{Submitted paper}
\maketitle

\begin{abstract}
Intelligent reflecting surfaces (IRSs) have emerged as a promising technology to enhance wireless communications in 5G-Advanced and 6G systems by dynamically shaping the propagation environment using controllable passive elements. However, the practical deployment of IRS-assisted systems faces significant challenges, particularly due to physical installation errors. These errors cause severe beam misalignment, which degrades beamforming accuracy and overall communication quality. To address this issue, we develop a phase calibration approach that compensates for the beam misalignment by estimating the installation error and applying appropriate phase offsets to the IRS control elements, without requiring mechanical readjustments. To overcome the high scanning overhead and the inability of existing methods to separate individual error components, we propose a measurement-efficient three-step calibration scheme that estimates the angle of arrival and angle of departure offsets using only a small number of received power measurements. Specifically, by integrating off-grid phase extraction based on Sinc curve fitting with an angular error decoupling process via a system of equations, the proposed method accurately isolates the system-wide angular errors from sparse measurement data. Simulation results demonstrate that the proposed scheme significantly restores the received power. Furthermore, compared to a baseline grid-based exhaustive search, our method reduces the required number of measurements. These results demonstrate the practical applicability of the proposed calibration scheme for IRS-assisted millimeter-wave networks under installation errors.
\end{abstract}



\IEEEpeerreviewmaketitle

\section{Introduction}
\label{section:Introduction}
\IEEEPARstart{W}{ith} the growing demand for high-capacity wireless communications and the anticipated expansion of 6G networks, including terrestrial and non-terrestrial infrastructures, there is an urgent need for high-speed, high-capacity wireless systems. This can be realized by exploiting high-frequency bands, such as millimeter-wave (mmWave), terahertz, and free-space optical communications, heavily empowering mobile edge computing architectures in non-terrestrial networks~\cite{1_Letaief_6GRoadmap, 2_Gong_IRSSurvey, Reham_survey}. However, these highly directional waves suffer severe attenuation from blockages. In parallel with physical layer advancements, efficient network resource management~\cite{Bo_IoT1} and distributed edge computing, including load-balanced federated learning mechanisms~\cite{Bo_IoT2, Bo_IoT3, Kato_brealout}, have been extensively studied to support the massive connectivity of next-generation wireless systems. Securing reliable coverage is a critical challenge, particularly in densely populated urban areas or indoor environments where non-line-of-sight (NLoS) communication is unavoidable due to severe blockages~\cite{highwaveprob,3_Chaccour_THz}.
To overcome this challenge, intelligent reflecting surface (IRS)-assisted systems have emerged as a foundational technology to enable flexible, energy-efficient, and ubiquitous 6G network deployments~\cite{XGMF, zhang2021}. An IRS consists of a large number of passive reflecting elements, each capable of independently adjusting the phase of the incident electromagnetic waves. By precisely controlling the phase shifts of these elements, the IRS can reflect signals in any desired direction, achieving passive beamforming without active transmission~\cite{IRS_hashida,5_Cui_NearField}.
Unlike conventional relays or repeaters, an IRS does not require active components such as power amplifiers or expensive RF chains, making it highly advantageous in terms of power consumption, hardware cost, and scalability. Due to these characteristics, even when buildings or obstacles block the direct path between a base station (BS) and user equipment (UE), the IRS can establish an artificial line-of-sight (LoS) propagation path, significantly expanding communication coverage at a low cost~\cite{6_Zhang_ActivePassive,6_Bjornson_Relay}. Against this background, performance evaluation, system design, and deployment optimization for IRS-assisted systems have been extensively studied~\cite{IRS_hibi, IRS_location, 7_Huang_EE_IRS}. Recently, these structural designs have further evolved to include advanced paradigms, such as stacked intelligent metasurfaces for precoding-free multiple access~\cite{Hashida_proceding} and hardware optimizations dealing with limited phase shift constraints~\cite{zhang2020}.

However, for the practical deployment of IRS in the real world, it is crucial to establish effective control schemes tailored to actual operational environments. When deploying an IRS in a real-world setting, physical installation errors inevitably occur due to deviations between the assumed and actual installation surfaces (e.g., surface tilt) or discrepancies in the relative positions of the IRS and the BS. If these errors are not properly accounted for and compensated during the beam control process, the resulting reflected beam will significantly deviate from the intended direction, leading to severe degradation in communication performance.
Among various sources of impairment, errors originating from physical deployment, such as IRS position and angle errors, have the most significant impact on beamforming accuracy. This is because these angular errors fundamentally disrupt the geometric relationship of the reflection phases, causing a significant shift in the reflected beam's direction. Furthermore, unlike internal errors such as phase quantization errors or control resolution limits, which can often be mitigated algorithmically, deployment-related errors necessitate a geometric compensation mechanism at the system level~\cite{needcalib,8_Zeng_3DDeployment}. Particularly in practical, low-overhead operational scenarios where the IRS controller relies directly on side information (e.g., UE coordinates) to calculate the reflection phases without conducting beam sweeping, uncalibrated installation errors render the geometric model completely inaccurate, resulting in catastrophic beam misalignment.

While there has been extensive discussion on IRS phase control and overall system optimization, systematic investigations into calibration and error compensation in the face of real-world installation errors remain insufficient. Many existing studies assume ideal installation conditions and perfect knowledge of geometric information, which are impractical in real-world environments where installing an IRS exactly as designed is difficult due to building shapes or space constraints. Consequently, the errors in the angle of arrival (AoA) and the angle of departure (AoD) caused by IRS orientation and position deviations pose a critical risk of rendering the entire system non-functional.
To fundamentally resolve the impact of these implementation-induced errors and fully unlock the potential of IRS technology, the introduction of a systematic ``calibration'' process is indispensable. In this paper, calibration refers to a series of processes that identify the error-inducing angular components and compensate for beam misalignment in software by adding offsets to the IRS control phases, entirely eliminating the need for physical readjustments. This initial calibration is not merely a temporary tuning task; it is a foundational technology for ensuring stable communication quality thereafter. Without calibration, the unpredictable nature of physical installation errors forces the system to perform time-consuming, exhaustive global beam sweeping to avoid missed detections, as even a slight surface tilt can massively deflect the beam away from its intended local neighborhood. However, once this initial calibration is completed and the system-wide true angular errors are identified, this massive spatial uncertainty is entirely resolved. Consequently, there is no longer a need to conduct exhaustive beam sweeping for every subsequent data transmission, allowing the IRS to accurately direct signals to the target continuously~\cite{11_Shi_FastBeamTraining, 12_Swindlehurst_ChannelEst}.
Motivated by this background, this paper proposes a resource-efficient calibration scheme that accurately estimates and compensates for the true offsets in the AoA and AoD through minimal received power measurements.

\subsection{Related Work}
\label{subsection:Related_Work}
\subsubsection{Codebook-Based Beam Sweeping}
In IRS-assisted systems, codebook-based beam sweeping is widely studied as a representative approach for determining the optimal reflection pattern~\cite{14_Ning_BeamTraining, 15_Wei_ChannelEst}. Beam sweeping involves sequentially switching the beam directions reflected by the IRS to search for the direction with the strongest response from the receiving terminal. This method allows communication to be established without prior exact angular information because it can identify the optimal path while accounting for the actual propagation environment and unknown errors. Particularly in the initial access phase of mmWave and terahertz networks, an exhaustive search over a predefined codebook is an effective means to prevent missed detections and maximize the success probability of connection~\cite{16_Alkhateeb_Initial, 17_Giordani_BeamManagement}. 

However, this approach merely selects a temporarily optimal beam for each communication session and does not fundamentally identify or correct the physical deployment errors inherent in the IRS system itself. Furthermore, because the IRS cannot emit beams autonomously and heavily relies on a feed beam from the BS, the overhead for beam management increases significantly. As the number of candidate beams managed by the IRS increases, the time required to transmit synchronization signal blocks or training pilots lengthens. This inevitably reduces the time and resources available for actual data communication, thereby severely degrading overall spectral efficiency. 

This overhead problem is particularly challenging for IRS devices that are inherently restricted by slow switching speeds. For example, liquid crystal-based IRSs, which feature low power consumption, cost-effectiveness, and high reconfiguration capabilities~\cite{liquid1, liquid2}, typically take milliseconds to seconds to physically update their molecular alignment and phase states~\cite{18_Foo_LC, 19_Alexandropoulos_Experiments}. Performing an exhaustive sweep utilizing hundreds or thousands of beam patterns per communication session is practically impossible for such devices, making real-time adaptation impractical. Therefore, rather than relying on brute-force sweeping for every transmission, it is essential to introduce a calibration technology that extracts and compensates for the geometric errors in advance. By correcting these errors at the system level, the precise phase shifts required for arbitrary directions can be calculated deterministically based merely on the location information of the target UE. This fundamental shift from trial-and-error beam sweeping to direct, location-based phase computation ultimately eliminates the prohibitive scanning costs in all subsequent communications.

\subsubsection{Calibration of IRS Element Errors}
To date, calibration techniques for IRS have primarily focused on compensating for element-wise phase errors caused by hardware imperfections. Phase errors inevitably occur in each reflecting element due to manufacturing limitations, aging degradation, or chip disconnections, which significantly deteriorate the passive beamforming gain~\cite{20_Badiu_PhaseError}. To address this issue, algorithms have been developed that use pilot signals to jointly estimate the user's channel state information (CSI) and the internal phase errors of the IRS, performing calibration in software~\cite{21_Liu_Calibration}.

However, these methods focus exclusively on the electrical errors of phase shifters and rely on the premise that the macroscopic physical placement and geometric orientation of the IRS panel are perfectly aligned with the design. If the IRS is physically misaligned or tilted in a real-world environment, the estimated CSI will be inconsistent with the assumed geometry, making it difficult to correctly isolate and estimate hardware errors using these methods. Furthermore, acquiring high-precision channel information for IRS-assisted communication requires a massive number of pilot signals~\cite{22_He_Cascaded2020, 23_Hu_TwoTimescale}, which presents the dilemma of increasing the overall system overhead.

While compensating for microscopic hardware-induced phase errors is important, macroscopic physical installation errors, such as deviations in placement position and tilt angle, fundamentally disrupt the reflection geometry and cause significant power degradation in practical operations. Consequently, it is inappropriate to directly apply existing element error calibration methods to the problem of physical installation errors.

\subsubsection{Geometric Calibration for Transceiver Position and IRS Installation Errors}
As an approach to compensate for installation errors associated with physical deployment, geometric relationship-based calibration and ubiquitous localization schemes have begun to be investigated~\cite{kizonCalib, zhang2022}. However, in practical deployment environments, accurately measuring the precise coordinates of transceivers and the IRS is highly challenging, making measurement biases inevitable. It has been revealed that even such a slight positional deviation can cause localization errors on the scale of tens of centimeters to several meters, as well as significant beam misalignment in IRS phase control. To calculate and correct this positional error, methods have been proposed that place dedicated measuring instruments, such as corner reflectors, at known locations to back-calculate the geometric offset from the shift in the peak of the signal reflected from the IRS.

However, applying this approach to the practical operation of large-scale communication networks presents several limitations. 
First, to identify errors with high precision, it is necessary to install a large number of receivers (Rx) or move existing Rx precisely to determine the peak position of the beam. Considering that the optimal placement of network nodes and resource allocation is inherently a highly complex optimization problem even in conventional dense wireless networks~\cite{BoLi_TMC2021}, this requirement would place a significant operational burden on service providers.
Second, this method focuses on correcting positional offsets and fails to adequately consider IRS orientation errors, which have the most significant impact on beam alignment.
Third, in real-world environments where both Rx position errors and IRS orientation errors occur simultaneously, it is impossible to decouple and individually identify the IRS's inherent orientation error and the transceiver's positional error solely from the apparent peak shift observed at a specific Rx.
Due to these shortcomings, existing geometric calibration methods are inadequate in complex real-world environments that contain unknown orientation errors. Therefore, there is a strong need for a novel mechanism that can accurately decouple and compensate for user-dependent positional errors and system-wide IRS orientation errors with only a small number of measurements.

\subsection{Contributions}
\label{subsection:Study_Contribution}
To address the limitations of existing calibration methods that rely on precise geometric knowledge or exhaustive scanning, this study introduces a novel three-step hierarchical phase calibration framework tailored for IRS-assisted systems suffering from physical installation errors. 
By sequentially integrating beam defocusing, an off-grid phase extraction technique, and a decoupling mechanism for angular errors, the proposed method achieves highly efficient and accurate calibration utilizing only received power measurements, while adhering to practical hardware constraints. A preliminary version of this work was presented at \cite{ICC_kami}; this journal paper significantly extends it by providing a complete three-step off-grid estimation and decoupling framework, accompanied by comprehensive analytical and simulation evaluations. The specific contributions are as follows:
\begin{itemize}
    \item In practical IRS deployments, physical installation errors, such as position shifts and surface tilts, cause severe beam misalignment, rendering traditional element-wise phase calibration methods ineffective. To address this problem, we formulate a comprehensive signal propagation model that encapsulates these macroscopic geometric imperfections. Based on this model, we propose an angle-level calibration approach that compensates for the errors in software by adjusting the phase control parameters, entirely eliminating the need for mechanical readjustments.

    \item To achieve sub-beamwidth calibration accuracy while strictly minimizing scanning time, we construct the first two stages of the three-step scheme: a rapid coarse search via beam defocusing followed by an off-grid phase extraction. Unlike a baseline grid-based exhaustive search that require dense measurements, our method leverages the theoretical characteristics of the Sinc function to perform curve fitting on a minimal set of coarse received power data. This technique infers the true off-grid peak position by fitting the analytical Sinc profile to the measured samples, achieving high accuracy with low measurement overhead over a wide range of initial error magnitudes.

    \item As the final stage to fundamentally identify the complex misalignment, we propose a novel error decoupling mechanism. In real-world environments, the observed beam deviation is a composite of errors dependent on both the AoA and the AoD. By formulating and solving a system of simultaneous equations based on the off-grid peaks, this mechanism successfully isolates and independently estimates the AoA and AoD offsets, enabling geometric calibration across the entire IRS system.

    \item We comprehensively validate the proposed three-step calibration scheme through extensive simulations. The results demonstrate that our method significantly reduces the required number of measurements compared to the exhaustive search baseline while achieving near-theoretical-limit angular estimation accuracy. Furthermore, we verify that the proposed scheme robustly restores the received power to levels comparable to an ideal, error-free deployment, thereby demonstrating its potential applicability to practical mmWave deployments.
\end{itemize}

\subsection{Paper Organization}
\label{subsection:Paper_Organization}
The remainder of this paper is organized as follows.
Section~\ref{section:System Model} presents the system model for the IRS-assisted mmWave network and the propagation channel model incorporating real-world installation errors. Furthermore, it discusses the severe impact of these geometric errors on beamforming and the limitations of existing methods. Based on this, we clarify the necessity of identifying installation errors and deriving phase offsets from limited measurement resources, as well as the requirements for designing a calibration algorithm that breaks the fundamental trade-off between maximizing estimation accuracy and minimizing scanning time.
Section~\ref{section:Proposal} introduces the core contribution of this paper: the resource-efficient three-step calibration scheme. We formulate the received power approximation equations based on the Sinc function, detail the mechanism for decoupling and accurately estimating the angular errors, and highlight the theoretical advantages of the proposed method over existing calibration approaches.
Section~\ref{section:Evaluation} evaluates the performance of the proposed method through extensive computer simulations. We demonstrate the effectiveness of our scheme by providing a quantitative analysis of the required number of measurements for calibration, the corresponding reduction in estimation error, and the robust restoration of received power.
Finally, Section~\ref{section:Conclusion} concludes the paper and discusses future research directions.

\section{System Model}
\label{section:System Model}
In this section, we define the system model for the IRS-assisted communication network and elucidate the mechanisms of macroscopic geometric errors (installation errors) that inevitably occur in practical deployments. Subsequently, we formulate the propagation channel model incorporating these errors. By demonstrating the performance degradation caused by beam misalignment and the limitations of existing methods, we clarify the problems to be solved in this study.

\begin{figure}[t]
    \centering
    \includegraphics[width=1.0\hsize]{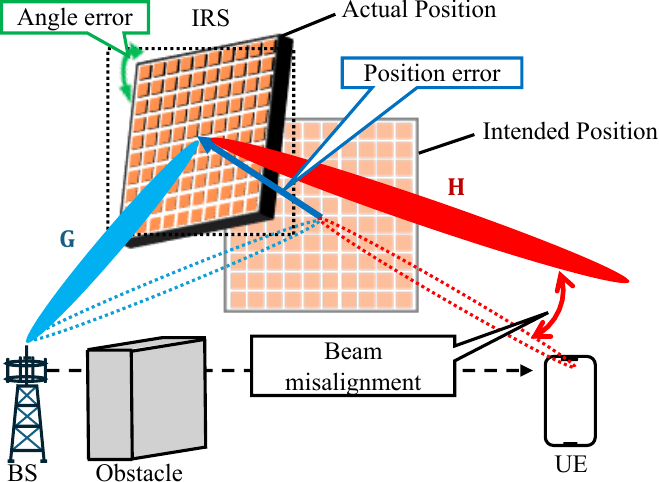}
    \caption{IRS-assisted communication system under installation errors.}
    \label{fig:system_model}
\end{figure}

\subsection{IRS Communication System}
\label{subsection:Assumed System}
In this study, we consider a downlink communication system consisting of a BS, a single IRS, and multiple UEs. We assume the BS and each UE are equipped with a single antenna. The IRS is modeled as a uniform planar array (UPA) consisting of $M \times N$ passive reflecting elements, which are aligned along the $x$-axis and $y$-axis with a uniform element spacing of $d$. Assuming an environment where the direct LoS path is severely blocked by obstacles, the BS communicates with UEs solely via an artificial propagation path established by the IRS. The communication system considered in this study is shown in Fig.~\ref{fig:system_model}.

During practical IRS deployment, differences between the angles assumed by the system controller and the actual angles are unavoidable because of structural constraints and surveying errors.The angular information used for reflection control inherently contains errors resulting from these deviations, which can be broadly classified into two categories: ``installation position errors'' and ``installation angle errors''.
\begin{itemize}
    \item Installation position error: This error arises from a translational misalignment between the assumed spatial coordinates of the IRS and its actual installation coordinates. This coordinate shift alters the relative AoA from the BS as seen by the IRS.
    \item Installation angle error: This error occurs when the surface of the IRS panel is fixed at a tilt relative to its intended design angle. For instance, if the IRS surface is tilted by $\Delta\theta$ relative to a specific axis, the relative AoA of the incident signal as seen from the IRS panel changes by $\Delta\theta$, and consequently, the AoD changes symmetrically by $\Delta\theta$. That is, the essential characteristic of an orientation error is that it simultaneously induces angular shifts of a similar magnitude in both the AoA and AoD.
\end{itemize}
If each error exists in isolation, only the corresponding error component needs to be estimated. However, in practical operational environments, it is rare for these position and orientation errors to exist independently; they typically occur simultaneously, resulting in complex and unpredictable angular deviations in both the AoA and AoD at the same time.

\begin{figure}[t]
    \centering
    \includegraphics[width=1.0\hsize]{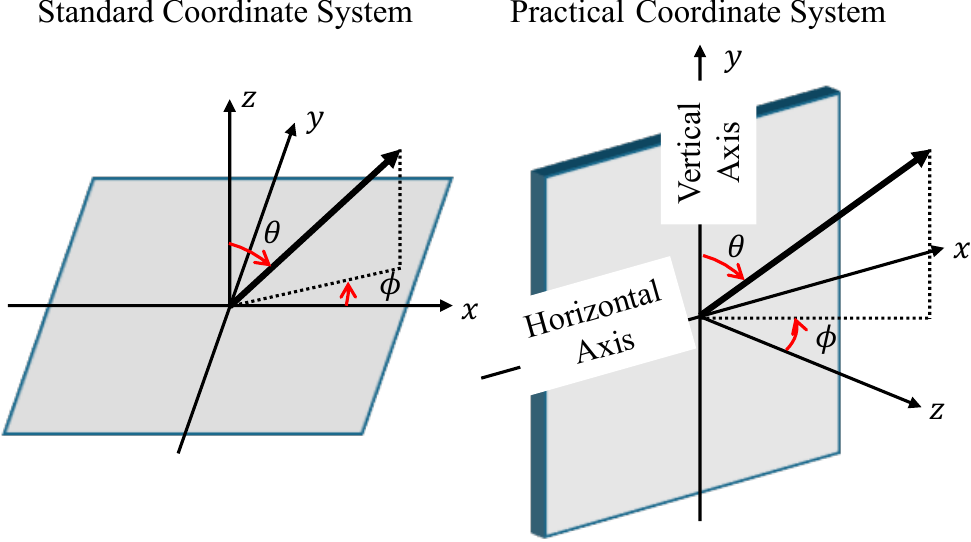}
    \caption{Definition of the 3D polar coordinate systems.}
    \label{fig:coordinate}
\end{figure}

\subsection{Channel Model}
\label{subsection:Channel Model}
In this subsection, we formulate the channel model for the IRS-assisted system in three-dimensional space and mathematically model the impact of macroscopic installation errors on received power. Assuming the BS and UEs are located in the far-field region of the IRS, electromagnetic waves propagate as plane waves with a carrier wavenumber $k=2\pi/\lambda$ (where $\lambda$ is the signal wavelength). Consequently, the spatial phase difference at each element depends purely on the angles of incidence and reflection.

To accurately model phase shifts and physical installation errors, we distinguish between a standard mathematical coordinate system and a practical deployment coordinate system.

\textbf{Standard Coordinate System:} As shown in Fig.~\ref{fig:coordinate} (left), the IRS is placed on the $xy$-plane with its broadside normal vector aligned with the $z$-axis. Wave directions are strictly defined by the azimuth angle $\phi$ and elevation angle $\theta$. This system is standard for array signal processing and computing the control phase matrix.

\textbf{Practical Coordinate System and Transformation:} In real-world deployments (e.g., a wall-mounted IRS), angles are conventionally defined using an upright system based on spatial horizontal and vertical axes, as illustrated in Fig.~\ref{fig:coordinate} (right). In practice, target angles defined in this system must be transformed into the standard coordinate system. Crucially, macroscopic installation errors manifest as geometric angular deviations during this coordinate transformation.

To account for these practical installation errors mathematically, we define the assumed azimuth and elevation angles for the incident direction from the BS in the standard coordinate system as $(\phi_{\rm{Tx}}^{\rm{a}}, \theta_{\rm{Tx}}^{\rm{a}})$, and the true angles, which include the aforementioned physical deviations, as $(\phi_{\rm{Tx}}^{\rm{r}}, \theta_{\rm{Tx}}^{\rm{r}})$. Similarly, for the reflection direction towards the user, the assumed angles are $(\phi_{\rm{Rx}}^{\rm{a}}, \theta_{\rm{Rx}}^{\rm{a}})$, and the true angles are $(\phi_{\rm{Rx}}^{\rm{r}}, \theta_{\rm{Rx}}^{\rm{r}})$.

Under the plane wave approximation, let $m \in \{0, 1, \dots, M-1\}$ and $n \in \{0, 1, \dots, N-1\}$ denote the element indices along the $x$- and $y$-axes, respectively. The incident channel $g_{m,n}$ from the transmitter (Tx) to the $(m,n)$-th element and the reflected channel $h_{m,n}$ to the measurement Rx are expressed as:
\begin{equation}
    g_{m,n} = \alpha_{\mathrm{i}} \exp\{jkd(m \sin\theta_{\rm{Tx}}^{\rm{r}} \cos\phi_{\rm{Tx}}^{\rm{r}} + n \sin\theta_{\rm{Tx}}^{\rm{r}} \sin\phi_{\rm{Tx}}^{\rm{r}})\},
\end{equation}
\begin{equation}
    h_{m,n} = \alpha_{\mathrm{r}} \exp\{jkd(m \sin\theta_{\rm{Rx}}^{\rm{r}} \cos\phi_{\rm{Rx}}^{\rm{r}} + n \sin\theta_{\rm{Rx}}^{\rm{r}} \sin\phi_{\rm{Rx}}^{\rm{r}})\}.
\end{equation}
Based on the assumed angles, the IRS calculates and applies an ideal linear phase shift $\Psi_{m,n}$ to steer the beam towards the Rx:
\begin{align}
    \Psi_{m,n} &= -kd \Big[ m(\sin\theta_{\rm{Tx}}^{\rm{a}} \cos\phi_{\rm{Tx}}^{\rm{a}} - \sin\theta_{\rm{Rx}}^{\rm{a}} \cos\phi_{\rm{Rx}}^{\rm{a}}) \nonumber \\
    &\qquad \quad + n(\sin\theta_{\rm{Tx}}^{\rm{a}} \sin\phi_{\rm{Tx}}^{\rm{a}} - \sin\theta_{\rm{Rx}}^{\rm{a}} \sin\phi_{\rm{Rx}}^{\rm{a}}) \Big].
\end{align}

Due to the mismatch between the assumed and true angles, phase errors ($\Delta\Psi_{\mathrm{i},m,n}$ and $\Delta\Psi_{\mathrm{r},m,n}$) occur on the incident and reflection sides at element $(m,n)$. Setting the first element $(0,0)$ as the phase reference, the combined geometric phase error $\Delta\Psi_{m,n} = \Delta\Psi_{\mathrm{i},m,n} + \Delta\Psi_{\mathrm{r},m,n}$ expands as follows:
\begin{align}
    \Delta\Psi_{m,n} &= kd \Big[ m(\sin\theta_{\rm{Tx}}^{\rm{r}} \cos\phi_{\rm{Tx}}^{\rm{r}} - \sin\theta_{\rm{Tx}}^{\rm{a}} \cos\phi_{\rm{Tx}}^{\rm{a}}) \nonumber \\
    &\qquad \quad + n(\sin\theta_{\rm{Tx}}^{\rm{r}} \sin\phi_{\rm{Tx}}^{\rm{r}} - \sin\theta_{\rm{Tx}}^{\rm{a}} \sin\phi_{\rm{Tx}}^{\rm{a}}) \Big]\nonumber \\
    &\quad - kd \Big[ m(\sin\theta_{\rm{Rx}}^{\rm{r}} \cos\phi_{\rm{Rx}}^{\rm{r}} - \sin\theta_{\rm{Rx}}^{\rm{a}} \cos\phi_{\rm{Rx}}^{\rm{a}})  \nonumber \\
    &\qquad \quad + n(\sin\theta_{\rm{Rx}}^{\rm{r}} \sin\phi_{\rm{Rx}}^{\rm{r}} - \sin\theta_{\rm{Rx}}^{\rm{a}} \sin\phi_{\rm{Rx}}^{\rm{a}}) \Big].
\end{align}
Here, by consolidating the components within the brackets, we define the linear phase gradient errors $\mu$ and $\nu$ across the entire array along the $x$- and $y$-axes, respectively, as follows:
\begin{align}
    \mu &= kd \Big[ (\sin\theta_{\rm{Tx}}^{\rm{r}} \cos\phi_{\rm{Tx}}^{\rm{r}} - \sin\theta_{\rm{Tx}}^{\rm{a}} \cos\phi_{\rm{Tx}}^{\rm{a}}) \nonumber \\
    &\qquad \quad - (\sin\theta_{\rm{Rx}}^{\rm{r}} \cos\phi_{\rm{Rx}}^{\rm{r}} - \sin\theta_{\rm{Rx}}^{\rm{a}} \cos\phi_{\rm{Rx}}^{\rm{a}}) \Big], \nonumber \\
    \nu &= kd \Big[ (\sin\theta_{\rm{Tx}}^{\rm{r}} \sin\phi_{\rm{Tx}}^{\rm{r}} - \sin\theta_{\rm{Tx}}^{\rm{a}} \sin\phi_{\rm{Tx}}^{\rm{a}}) \nonumber \\
    &\qquad \quad - (\sin\theta_{\rm{Rx}}^{\rm{r}} \sin\phi_{\rm{Rx}}^{\rm{r}} - \sin\theta_{\rm{Rx}}^{\rm{a}} \sin\phi_{\rm{Rx}}^{\rm{a}}) \Big].
\end{align}
Consequently, the combined phase error at each element is expressed in a compact form as $\Delta\Psi_{m,n} = m\mu + n\nu$.
\begin{figure}[t]
    \centering
    \includegraphics[width=1.0\hsize]{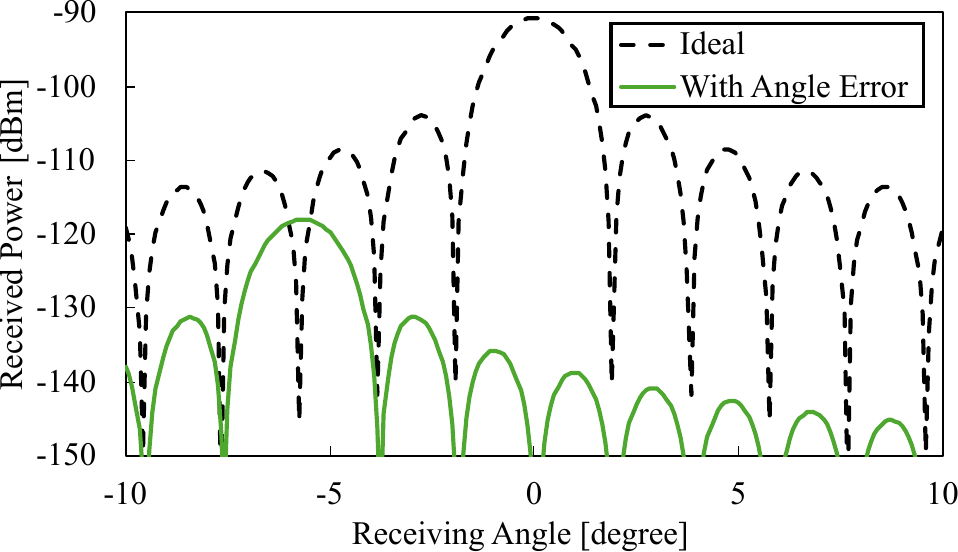}
    \caption{Beam pattern under installation angle error.}
    \label{fig:Angle}
\end{figure}
\begin{figure}[t]
    \centering
    \includegraphics[width=1.0\hsize]{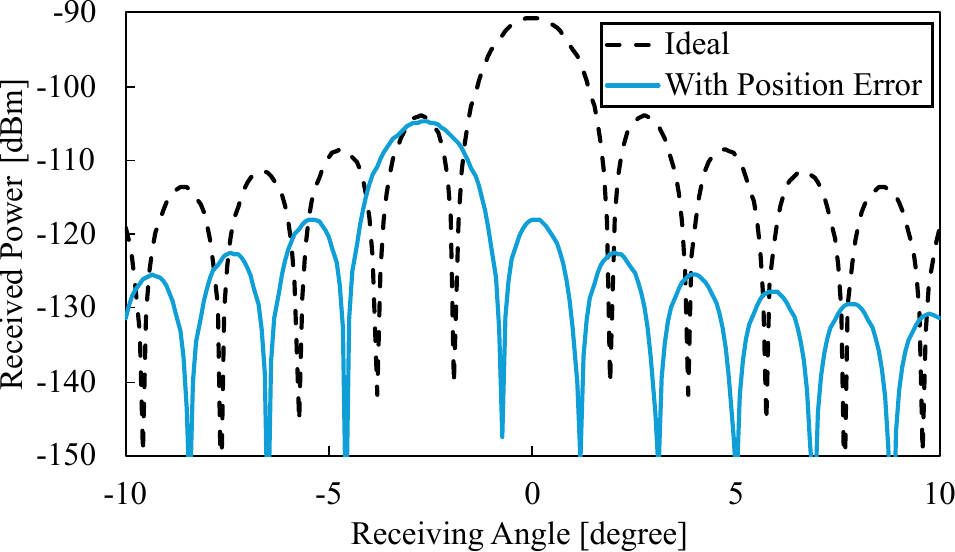}
    \caption{Beam pattern under installation position error.}
    \label{fig:Position}
\end{figure}
To clarify the impact on the overall system, we formulate the above in matrix notation. Let the true channel vectors be $\mathbf{G}^{\rm{r}}, \mathbf{H}^{\rm{r}} \in \mathbb{C}^{MN \times 1}$, the assumed channel vectors be $\mathbf{G}^{\rm{a}}, \mathbf{H}^{\rm{a}} \in \mathbb{C}^{MN \times 1}$, and the IRS phase shift matrix be $\mathbf{\Phi} = \mathrm{diag}(\exp(j\Psi_{0,0}), \dots, \exp(j\Psi_{M-1,N-1})) \in \mathbb{C}^{MN \times MN}$.
We aggregate the spatial errors across the entire array into a single diagonal matrix $\mathbf{\Theta} \in \mathbb{C}^{MN \times MN}$ with the first element $(0,0)$ set as the phase reference:
\begin{equation}
    \mathbf{\Theta} = \mathrm{diag}(\exp\{j(0\mu + 0\nu)\}, \dots, \exp\{j(M-1)\mu + (N-1)\nu)\}).
\end{equation}
Letting $x$ be the transmitted signal with unit power ($\mathbb{E}[|x|^2]=1$) and $P_{\rm{Tx}}$ be the transmit power, the received signal $y$ and received power $P_{\rm{Rx}}$ at the user (with noise $n$) are formulated as:
\begin{equation}
    y = \sqrt{P_{\rm{Tx}}} (\mathbf{H}^{\rm{r}})^H \mathbf{\Phi} \mathbf{G}^{\rm{r}} x + n = \sqrt{P_{\rm{Tx}}} (\mathbf{H}^{\rm{a}})^H \mathbf{\Theta} \mathbf{\Phi} \mathbf{G}^{\rm{a}} x + n,
\end{equation}
\begin{equation}
    P_{\rm{Rx}} = P_{\rm{Tx}} \left\vert{} (\mathbf{H}^{\rm{a}})^H \mathbf{\Theta} \mathbf{\Phi} \mathbf{G}^{\rm{a}} \right\vert{}^2.
\end{equation}
As is evident from the equations, $\mathbf{\Theta}$, induced by installation errors, forms a linear phase gradient ($\mu, \nu$) across the array, geometrically destroying the focusing effect of the applied $\mathbf{\Phi}$. This is the fundamental cause of the severe degradation in $P_{\rm{Rx}}$.

\begin{figure*}[t]
    \centering
    \includegraphics[width=1.0\hsize]{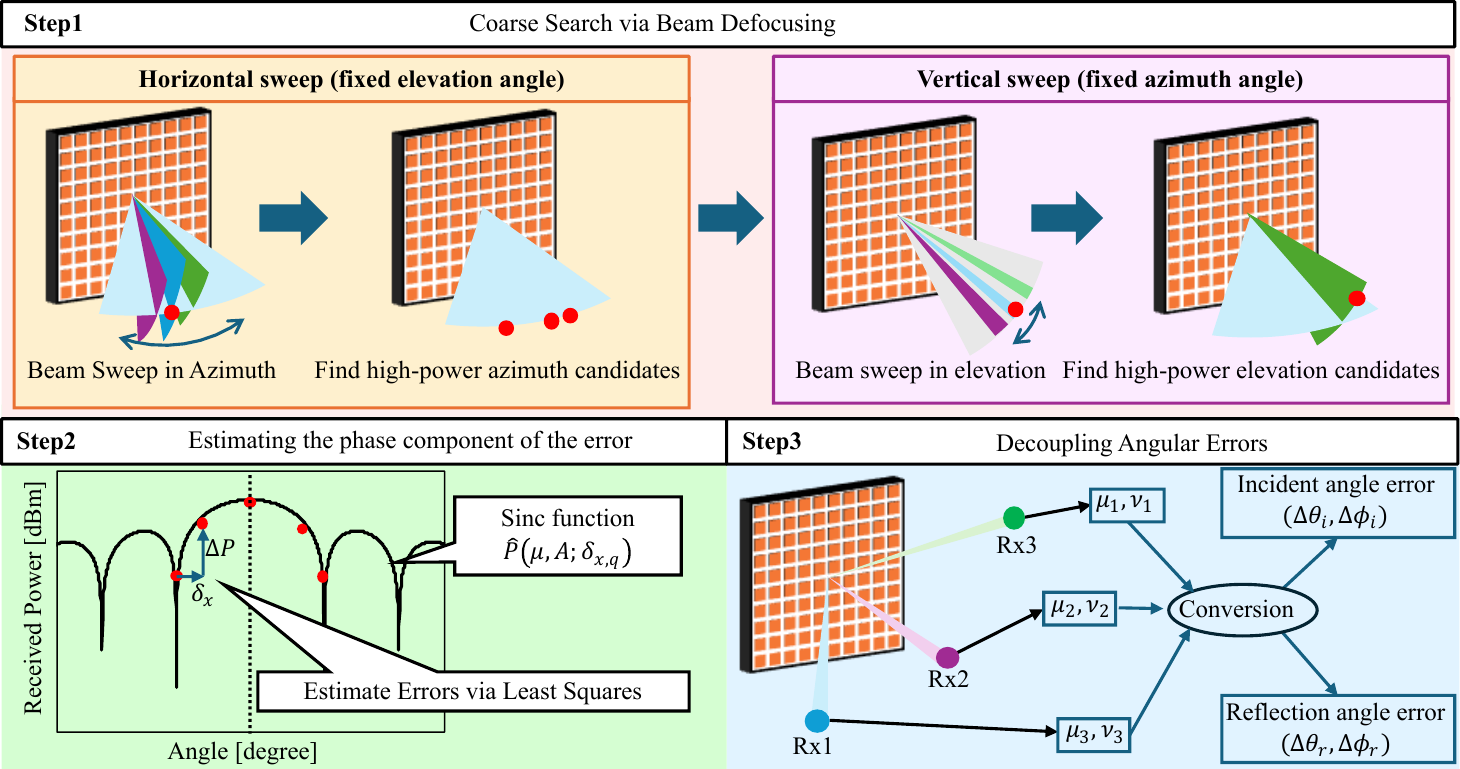}
    \caption{Overview of the proposed three-step calibration scheme.}
    \label{fig:proposal}
\end{figure*}

\subsection{Impact of Misalignment and Problem Statement}
\label{subsection:Impact}
This subsection discusses the severe impact that the macroscopic installation errors formulated in the previous section have on the communication quality of the system. Figs.~\ref{fig:Angle} and~\ref{fig:Position} illustrate the spatial distribution of the received power when the installation angle error and the installation position error exist independently, respectively.

In an ideal environment (without errors, indicated by the black dashed lines), the beam is accurately focused such that the received power is maximized in the intended direction. However, in environments where installation errors are present (indicated by the green and blue solid lines), it can be observed that the peak position of the main lobe deviates significantly by several degrees in both cases. Due to this severe beam misalignment, the received power in the intended communication direction drops dramatically, resulting in a severe degradation of the inherent passive beamforming gain of the IRS.

Notably, each error component impacts the beam pattern differently. Since the received power is evaluated by sweeping the beam solely in the azimuthal direction at a fixed elevation angle, the curves can be interpreted as follows:
\begin{itemize}
    \item \textbf{Azimuth vs. Elevation Errors:} Azimuth errors directly shift the peak angle along the horizontal axis. Conversely, elevation errors vertically deflect the true 3D beam peak away from the fixed observation plane, causing a substantial overall attenuation of the received power in the azimuthal cross-section.
    \item \textbf{Impact of Angle Error:} As shown in Fig.~\ref{fig:Angle}, the physical rotation (tilt) of the IRS panel causes a more severe impact. Because the tilt simultaneously affects both the AoA from the BS and the AoD towards the user, the azimuthal peak shifts by approximately twice the physical angle error, accompanied by substantial power attenuation.
    \item \textbf{Impact of Position Error:} As shown in Fig.~\ref{fig:Position}, a spatial position error of the IRS shifts the beam's peak angle by the exact amount of the given error.
\end{itemize}
Consequently, macroscopic geometric offsets significantly degrade the received power in the target direction. This necessitates a calibration scheme that accurately identifies and compensates for these unknown errors via IRS phase control.

As an intuitive approach to identifying this geometric offset, one could consider applying a straightforward beam-sweep techniques to the calibration process. Specifically, this method involves densely setting up numerous observation points (a search grid) in the space surrounding the Tx and Rx, then exhaustively scanning the beam to find the point where the received power is maximized, thereby calculating the amount of deviation from the expected coordinates. However, applying this method to actual systems is impractical. This is because finding the true peak position with high precision requires dividing the space into fine segments; the wider the uncertainty caused by installation errors (the range to be searched), the number of required measurements and the scanning time increase rapidly as the search range widens.

In light of these challenges, the objectives of this research are twofold. First, we aim to construct a framework that accurately identifies unknown installation errors based solely on power measurements from a small number of Rx, rather than conducting an exhaustive spatial search. Second, we aim to achieve ``angle-level'' calibration using the identified errors. In the calibration method proposed in this study, rather than physically readjusting the hardware's installation position, we take a software-based approach by adding the estimated errors as permanent offset values to the control parameters for the incident and reflection angles. By adopting this correction method, the beam---which deviated due to the effects of errors prior to calibration---can be controlled accurately and stably in all directions after calibration. Therefore, the calibration proposed by this method is not merely a temporary adjustment measure. It plays an indispensable role in the operation of the IRS system as a general-purpose control platform that absorbs unknown installation errors within the system, thereby eliminating the beam training overhead for all subsequent data communications. However, achieving this permanent software calibration relies fundamentally on successfully extracting the true angular errors from highly limited power samples. Consequently, the primary challenge of this paper is to design an algorithm that simultaneously resolves the conflicting trade-offs of maximizing angular estimation accuracy and minimizing measurement time.

\section{Three-Step Hierarchical Calibration Scheme}
\label{section:Proposal}
In this section, we present the proposed three-step hierarchical calibration scheme. As discussed in the previous section, the fundamental challenge is to accurately identify angular errors without incurring prohibitive scanning overhead. To resolve this trade-off, our scheme divides the calibration process into three synergistic stages, each serving a distinct purpose as illustrated in Fig.~\ref{fig:proposal}. First, Step 1 introduces a two-stage coarse search via beam defocusing to efficiently capture the misaligned main lobe within a limited scanning time. Subsequently, Step 2 leverages Sinc-curve fitting to mathematically infer highly precise off-grid phase gradients directly from the coarsely observed power patterns, entirely bypassing the need for dense measurement grids. Finally, Step 3 formulates a system of equations across multiple measurement points to decouple and independently estimate the intertwined incident and reflection angular errors. The detailed methodologies for each step are explained below.

\subsection{Step 1: Coarse Search via Beam Defocusing}
\label{subsection:Step1}
In situations where the main lobe severely deviates from the Rx due to unknown installation errors, the objective of this step is to find a baseline IRS pattern (peak direction $\Phi_0$) that captures the Rx within the main lobe using a minimal number of scans. Precise error estimation is temporarily ignored to prioritize directing meaningful power to the Rx.

In initial access and calibration, conducting an exhaustive search across the two-dimensional angular space (azimuth and elevation) incurs prohibitive measurement time. To reduce the number of scans, it is essential to form a wide beam that covers a large spatial area~\cite{22_He_Cascaded2020}. While BS array antennas can broaden their beamwidth by deactivating elements to reduce the aperture size, an IRS, being entirely passive, must achieve this through phase control alone.

To intentionally expand the IRS beamwidth in a system premised on far-field propagation, we introduce a phase control technique based on the principle of ``defocusing''~\cite{24_Bjornson_Physics, 26_Defocal_NearField}. Specifically, a quadratic phase term (spherical phase) $\Psi_{m,n}^{\rm{d}}$ based on virtual focal distances $Z_f$ derived from the Fresnel (paraxial) approximation~\cite{5_Cui_NearField} is superimposed onto the linear phase gradient $\Psi_{m,n}(\phi, \theta)$ used to steer a standard far-field beam toward a specific direction $(\phi, \theta)$:
\begin{equation}
    \Psi_{m,n}^* = \Psi_{m,n}(\phi, \theta) + \Psi_{m,n}^{\rm{d}}(Z_{f,x}, Z_{f,y}) \pmod{2\pi},
\end{equation}
\begin{equation}
    \Psi_{m,n}^{\rm{d}}(Z_{f,x}, Z_{f,y}) = \frac{k}{2} \left( \frac{(md)^2}{Z_{f,x}} + \frac{(nd)^2}{Z_{f,y}} \right).
\end{equation}
Here, $Z_{f,x}$ and $Z_{f,y}$ denote the virtual focal distances along the $x$- and $y$-axes, respectively. This quadratic phase term acts similarly to a concave or convex lens in optics. By artificially applying phase curvature on the IRS to the far-field plane wave, it prevents the reflected energy from concentrating in a specific direction, thereby generating a diffused beam with broad coverage in the angular domain along the specified axis. Although widening the beamwidth inevitably causes a reduction in the peak reflection gain~\cite{beamwidth}, this power drop is generally acceptable and does not impose severe distance restrictions for calibration measurements conducted during the initial setup phase.

In the proposed scheme, the required number of measurements is significantly reduced by leveraging the aforementioned defocusing technique to decouple the two-dimensional search into two independent one-dimensional searches. Specifically, a strong defocusing effect is first applied exclusively along the $y$-axis (i.e., by setting a small $Z_{f,y}$ while $Z_{f,x} \to \infty$). This generates a fan beam that is broadened in the vertical direction, enabling an efficient horizontal sweep across the azimuth domain. Subsequently, based on the received power measured during this horizontal sweep, a few promising azimuth candidates yielding the highest power levels are extracted. For each of these extracted azimuth candidates, the defocusing effect is then applied along the $x$-axis (i.e., by setting a small $Z_{f,x}$ while $Z_{f,y}\to \infty$). With the beam now broadened in the horizontal direction, a vertical sweep across the elevation domain is performed. Finally, based on the combined results of these horizontal and vertical sweeps, the specific combination of azimuth and elevation angles that maximizes the received power is identified. This combination is then established as the reference phase shift configuration for the subsequent step.

\subsection{Step 2: Off-Grid Phase Extraction via Sinc-Curve Fitting}
\label{subsection:Step2}
The objective of this step is to extract the true phase gradients ($\mu$ in the $x$-direction and $\nu$ in the $y$-direction) with high precision using only a few power measurements around the coarse main lobe captured in Step 1. Instead of densely discretizing the grid to exhaustively search for the peak, we mathematically pinpoint the true off-grid peak position by curve-fitting the spatial distribution of the received power against a theoretical model.

This curve-fitting approach offers significant practical advantages. First, because the theoretical profile of the power distribution around the main lobe is known, the true peak position (off-grid phase component) can be inferred from a few coarse samples within a narrow range, thereby significantly reducing the required number of measurements. Second, macroscopic power variations caused by unknown channel fading and power degradation due to orthogonal errors are primarily consolidated into the amplitude parameter $A$. Although the nuisance parameter $A$ cannot completely eliminate complex spatial fading fluctuations, it effectively absorbs variations in the baseline power level and orthogonal attenuation. This formulation prevents these uncertainties from directly disrupting the peak estimation. By restricting the search variables purely to the phase gradient and amplitude, the optimization process becomes highly stable, demonstrating high estimation accuracy and robustness even in low signal-to-noise ratio (SNR) environments.

To formulate this mathematically, according to the model in Section~\ref{section:System Model}, the actual received signal $y$ in the presence of array phase gradient errors $\mu$ and $\nu$ is expressed as follows, letting $\alpha_{\rm{i}} \alpha_{\rm{r}}$ be the ideal channel gain:
\begin{equation}
    y = \alpha_{\rm{i}} \alpha_{\rm{r}} \sum_{m=0}^{M-1} \exp(jm\mu) \sum_{n=0}^{N-1} \exp(jn\nu).
\end{equation}
By applying the formula for the sum of a geometric progression, the actual received power $\widetilde{P}(\mu, \nu) = \vert{}y\vert{}^2$ is analytically derived as:
\begin{equation}
    \widetilde{P}(\mu, \nu) = \vert{}\alpha_{\rm{i}} \alpha_{\rm{r}}\vert{}^2 \left[ \frac{\sin(M\mu/2)}{\sin(\mu/2)} \right]^2 \left[ \frac{\sin(N\nu/2)}{\sin(\nu/2)} \right]^2.
\end{equation}
By rearranging this equation using the ideal maximum received power $P^{*} = \vert{}\alpha_{\rm{i}} \alpha_{\rm{r}}\vert{}^2 M^2 N^2$ when no errors are present, the power distribution is represented by the product of squared Dirichlet kernels (periodic Sinc functions):
\begin{equation}
    \widetilde{P}(\mu, \nu) = P^{*} \left[ \frac{\sin(M\mu/2)}{M \sin(\mu/2)} \right]^2 \left[ \frac{\sin(N\nu/2)}{N \sin(\nu/2)} \right]^2.
\end{equation}

Using the baseline phase shift $\Phi_0$ obtained from the coarse search in Step 1, we apply a few small, known phase-gradient perturbations $\delta_{x,q} \; (q=1,2,\dots,Q)$ in the $x$-direction. The phase gradient in the $x$-direction then becomes $\mu + \delta_{x,q}$.
It is crucial to note that when applying tilts solely in the $x$-direction, the $y$-direction component $\nu$ remains constant. Therefore, all uncertain factors, such as the unknown ideal power $P^{*}$ and the attenuation term caused by the orthogonal error, can be aggregated into a single unknown amplitude parameter $A$:
\begin{equation}
    A = P^{*} \left[ \frac{\sin(N\nu/2)}{N \sin(\nu/2)} \right]^2.
\end{equation}
Consequently, the predicted received power $\widehat{P}$ when the $q$-th tilt is applied is simplified into a single-variable function:
\begin{equation}
    \widehat{P}(\mu, A; \delta_{x,q}) = A \left[ \frac{\sin(M(\mu + \delta_{x,q})/2)}{M \sin((\mu + \delta_{x,q})/2)} \right]^2.
\end{equation}
Based on this theoretical model, we jointly estimate the unknown phase gradient $\mu$ and amplitude $A$ using nonlinear least squares to minimize the sum of squared errors between the measured power $P_q$ and the predicted power $\widehat{P}$:
\begin{equation}
    \{\hat{\mu}, \hat{A}\} = \arg\min_{\mu, A} \sum_{q=1}^{Q} \left\vert{} P_q - \widehat{P}(\mu, A; \delta_{x,q}) \right\vert{}^2.
\end{equation}
The phase gradient $\nu$ can be independently estimated by similarly applying minute tilts $\delta_{y,q}$ in the $y$-direction.

\begin{algorithm}[t]
\caption{Three-Step Calibration Scheme for Installation Errors}
\label{alg:three_step_calibration}
\begin{algorithmic}[1]
\REQUIRE IRS elements $M \times N$, Rx positions $\mathbf{p}_{\mathrm{Rx}, l} \; (l=1,\dots,L, \; L \ge 3)$ \\
Search ranges $\Phi_{\mathrm{S}}, \Theta_{\mathrm{S}}$, step sizes $\Delta\phi_{\mathrm{s}}, \Delta\theta_{\mathrm{s}}$, candidates $N_{\mathrm{c}}$
\ENSURE Decoupled angular errors $(\Delta\phi_{\mathrm{Tx}}, \Delta\theta_{\mathrm{Tx}}, \Delta\phi_{\mathrm{Rx}}, \Delta\theta_{\mathrm{Rx}})$
\STATE \textit{Step 1: Coarse Search via Beam Defocusing}
\STATE Set virtual focal distance $Z_{f,y}$ to defocus beam vertically.
\STATE Sweep azimuth angle $\phi \in \Phi_{\mathrm{S}}$ with step $\Delta\phi_{\mathrm{s}}$.
\STATE Select top $N_{\mathrm{c}}$ azimuth candidates $\phi_{\mathrm{c}}$ yielding maximum power.
\STATE Set virtual focal distance $Z_{f,x}$ to defocus beam horizontally.
\STATE Sweep elevation angle $\theta \in \Theta_{\mathrm{S}}$ with step $\Delta\theta_{\mathrm{s}}$ at each $\phi_{\mathrm{c}}$.
\STATE Determine baseline phase shift matrix $\mathbf{\Phi}_{0, l}$ from the best $(\phi, \theta)$ pair.
\STATE \textit{Step 2: Off-Grid Phase Extraction via Sinc-Curve Fitting}
\FOR{each Rx location $l = 1$ to $L$}  
    \STATE Apply $Q$ minute phase tilts $\delta_{x,q}$ ($q=1,\dots,Q$) to $\mathbf{\Phi}_{0, l}$ and measure power $P_{x,q}$.
    \STATE Solve $\arg\underset{\mu_l, A}\min \sum_{q=1}^{Q} |P_{x,q} - \widehat{P}(\mu_l, A)|^2$ to extract phase gradient $\mu_l$.
    \STATE Apply $Q$ minute phase tilts $\delta_{y,q}$ ($q=1,\dots,Q$) to $\mathbf{\Phi}_{0, l}$ and measure power $P_{y,q}$.
    \STATE Solve $\arg\underset{\nu_l, B}\min \sum_{q=1}^{Q} |P_{y,q} - \widehat{P}(\nu_l, B)|^2$ to extract phase gradient $\nu_l$.
\ENDFOR
\STATE \textit{Step 3: Decoupling Angular Errors via Overdetermined System}
\STATE Construct nonlinear simultaneous equations using difference pairs from sets $\{\mu_1, \dots, \mu_L\}$ and $\{\nu_1, \dots, \nu_L\}$.
\STATE Run nonlinear least squares optimization to find reflection errors $(\Delta\phi_{\mathrm{Rx}}, \Delta\theta_{\mathrm{Rx}})$.
\STATE Substitute reflection errors back into original equations to find incident errors $(\Delta\phi_{\mathrm{Tx}}, \Delta\theta_{\mathrm{Tx}})$.
\RETURN $(\Delta\phi_{\mathrm{Tx}}, \Delta\theta_{\mathrm{Tx}}, \Delta\phi_{\mathrm{Rx}}, \Delta\theta_{\mathrm{Rx}})$
\end{algorithmic}
\end{algorithm}
\subsection{Step 3: Decoupling Angular Errors from Extracted Phase Gradients}
\label{subsection:Step3}
The phase gradients $\hat{\mu}$ and $\hat{\nu}$ extracted in Step 2 are composite components in which the incident angle error (BS-IRS) and the reflection angle error (IRS-user) are aggregated. The objective of this step is to construct a system of equations from the phase gradients obtained at multiple measurement points and to decouple these intertwined error components, thereby recovering the individual angular error components (azimuth and elevation offsets).

Following the definitions in Section~\ref{section:System Model}, the estimated phase gradients $\hat{\mu}_l$ and $\hat{\nu}_l$ at the $l$-th measurement point are expressed as the sum of the incident-side error functions $\Delta u_{\rm{Tx}}, \Delta v_{\rm{Tx}}$ and the reflection-side error functions $\Delta u_{{\rm{Rx}},l}, \Delta v_{{\rm{Rx}},l}$:
\begin{align}
    \label{eq:munu}
    \hat{\mu}_l &= kd \left( \Delta u_{\rm{Tx}}(\Delta\phi_{\rm{Tx}}, \Delta\theta_{\rm{Tx}}) - \Delta u_{{\rm{Rx}},l}(\Delta\phi_{\rm{Rx}}, \Delta\theta_{\rm{Rx}}) \right), \nonumber\\
    \hat{\nu}_l &= kd \left( \Delta v_{\rm{Tx}}(\Delta\phi_{\rm{Tx}}, \Delta\theta_{\rm{Tx}}) - \Delta v_{{\rm{Rx}},l}(\Delta\phi_{\rm{Rx}}, \Delta\theta_{\rm{Rx}}) \right).
\end{align}
Here, each error function is defined using the assumed angles and the unknown angular offsets as follows:
\begin{align}
    \Delta u_{\rm{Tx}} &= \cos(\phi_{\rm{Tx}}^{\rm{a}} + \Delta\phi_{\rm{Tx}})\sin(\theta_{\rm{Tx}}^{\rm{a}} + \Delta\theta_{\rm{Tx}}) \nonumber\\
    &\quad - \cos\phi_{\rm{Tx}}^{\rm{a}}\sin\theta_{\rm{Tx}}^{\rm{a}}, \nonumber\\
    \Delta v_{\rm{Tx}} &= \sin(\phi_{\rm{Tx}}^{\rm{a}} + \Delta\phi_{\rm{Tx}})\sin(\theta_{\rm{Tx}}^{\rm{a}} + \Delta\theta_{\rm{Tx}}) \nonumber\\
    &\quad - \sin\phi_{\rm{Tx}}^{\rm{a}}\sin\theta_{\rm{Tx}}^{\rm{a}}.
\end{align}
The reflection-side functions $\Delta u_{{\rm{Rx}},l}$ and $\Delta v_{{\rm{Rx}},l}$ are similarly defined using the assumed angles $(\phi_{{\rm{Rx}},l}^{\rm{a}}, \theta_{{\rm{Rx}},l}^{\rm{a}})$ of each measurement point. A crucial point is that even if the Rx position (measurement point) changes, the physical orientation errors of the IRS, $\Delta\phi_{{\rm{Rx}}}$ and $\Delta\theta_{{\rm{Rx}}}$, as well as the incident-side components $\Delta u_{\rm{Tx}}$ and $\Delta v_{\rm{Tx}}$, remain constant.
Therefore, by taking the difference between the phase gradients of two measurement points ($l=1, 2$), the unknown incident-side components are canceled out, deriving equations that contain only the reflection-side unknowns:
\begin{align}
    \hat{\mu}_2 - \hat{\mu}_1 &= kd \Big( \Delta u_{{\rm{Rx}},1}(\Delta\phi_{\rm{Rx}}, \Delta\theta_{\rm{Rx}}) \nonumber\\
    &\quad - \Delta u_{{\rm{Rx}},2}(\Delta\phi_{\rm{Rx}}, \Delta\theta_{\rm{Rx}}) \Big), \nonumber\\
    \hat{\nu}_2 - \hat{\nu}_1 &= kd \Big( \Delta v_{{\rm{Rx}},1}(\Delta\phi_{\rm{Rx}}, \Delta\theta_{\rm{Rx}}) \nonumber\\
    &\quad - \Delta v_{{\rm{Rx}},2}(\Delta\phi_{\rm{Rx}}, \Delta\theta_{\rm{Rx}}) \Big).
\end{align}
Because the above simultaneous equations provide two independent equations for two unknowns ($\Delta\phi_{\rm{Rx}}, \Delta\theta_{\rm{Rx}}$), they can theoretically be uniquely solved given measurement data from just two points. Once the reflection-side errors are determined, the incident-side errors ($\Delta\phi_{\rm{Tx}}, \Delta\theta_{\rm{Tx}}$) can be sequentially derived by substituting the results back into \eqref{eq:munu}.
However, because these equations are highly nonlinear involving trigonometric functions, directly solving them analytically is difficult. Therefore, in practical system implementation, we solve the equations using nonlinear least-squares optimization (e.g., the Levenberg-Marquardt algorithm)~\cite{27_Marquardt_LM, 28_Nocedal_Optimization} to numerically search for the solution that minimizes the sum of squared residuals with the error functions.
Furthermore, in real-world environments, uncertainties such as measurement noise, fading, and spatial channel correlation inevitably exist. Relying solely on the theoretical minimum requirement of two points poses a risk of converging to local optima or suffering from degraded estimation accuracy due to noise. To ensure the robustness of the calibration, our method constructs an overdetermined system by utilizing $L \ge 3$ measurement points. By incorporating redundant constraints obtained from multiple difference pairs into the nonlinear least squares optimization, the influence of noise is averaged out, achieving highly accurate and stable identification of installation errors.
The complete workflow of the proposed three-step calibration scheme is summarized in Algorithm~\ref{alg:three_step_calibration}.

\begin{table}[t]
\centering
\caption{Key Simulation Parameters}
\label{tab:sim_parameters}
\begin{tabular}{l c}
\hline
Parameter & Value \\
\hline
Carrier frequency & $28$~GHz \\
Number of IRS elements ($M \times N$) & $60 \times 60$ \\
Element spacing ($d$) & $\lambda / 2$ \\
Transmit power & $20$~dBm \\
Baseline SNR & $20$~dB \\
Number of BS antennas & $1$\\
Number of UE antennas & $1$\\
BS-IRS / IRS-UE distance & $30.0$~m \\
The angle of incidence $(\phi, \theta)$ & $(-30^\circ, 30^\circ)$\\
Rician $K$-factor & $0$ -- $30$~dB \\
Maximum initial installation error & $1.0^\circ$ -- $20.0^\circ$ \\
Monte Carlo trials & $100$ \\
\hline
\multicolumn{2}{l}{\textbf{Proposed Scheme Base Parameters}} \\
\hline
Number of Rx points ($L$) & $3$, $5$ \\
Coarse sweep step & $1.5^\circ$ -- $5.0^\circ$ \\
Number of Top Horizontal Patterns ($N_{\mathrm{c}}$) & $3$ -- $20$\\
Defocus distance ($Z_f$) & $3.0$~m \\
Number of minute tilts ($Q$) & $10$, $20$ \\

\hline
\end{tabular}
\end{table}

\section{Performance Evaluation}
\label{section:Evaluation}
In this section, we evaluate the performance of the proposed three-step calibration scheme through computer simulations. The objective of this study is to recover the passive beamforming gain of the IRS while minimizing communication overhead in environments with physical installation errors. Therefore, this evaluation primarily focuses on the trade-off between the number of measurements and estimation accuracy. Furthermore, we conduct a comprehensive evaluation of the scheme's effectiveness against varying magnitudes of installation errors and its robustness to fading, as characterized by the Rician $K$-factor.

\subsection{Simulation Settings}
In this simulation, we evaluate the performance of the proposed scheme in an error-prone environment to confirm the improvement in received power and the reduction of estimation errors after calibration. The key simulation parameters, excluding the specific Rx coordinates, are summarized in Table~\ref{tab:sim_parameters}.

We consider a system comprising one BS and one IRS, where the BS transmission beam is directed precisely at the center of the IRS. The direct LoS path between the BS and the UE is assumed to be completely blocked, and the propagation channel is modeled as a fading environment based on a random Rician fading model. During each Monte Carlo trial, initial installation errors are randomly injected into both the Tx and Rx sides within a predefined maximum error range. It should be noted that certain parameters, such as the Rician $K$-factor and the maximum initial error, vary depending on the specific evaluation scenario.

For the proposed calibration scheme, $L$ Rx points ($L=3$ or $5$) are deployed evenly across a reflection azimuth range of $0^\circ$ to $60^\circ$. Specifically, the angular coordinates $(\phi, \theta)$ of the five receivers are configured as $(0^\circ, 110^\circ)$, $(60^\circ, 70^\circ)$, $(30^\circ, 90^\circ)$, $(15^\circ, 80^\circ)$, and $(45^\circ, 100^\circ)$. These specific angular combinations are selected to ensure a wide spatial spread, which prevents ill-conditioned scenarios and guarantees numerical stability when solving the overdetermined system of equations.

To quantitatively assess the calibration performance, we utilize the following two metrics, each derived from the average of $100$ independent trials:
\begin{itemize}
    \item \textbf{Residual Error:} The sum of the spatial angular differences between the actual and assumed direction vectors for both the Tx and Rx. Let $\mathbf{v}_{\rm tx}$ and $\mathbf{v}_{\rm rx}$ be the unit direction vectors pointing to the actual Tx and Rx positions, and let $\hat{\mathbf{v}}_{\rm tx}$ and $\hat{\mathbf{v}}_{\rm rx}$ be their corresponding assumed direction vectors. The residual error $E_{\rm r}$ is defined as $E_{\rm r} = \angle(\mathbf{v}_{\rm tx}, \hat{\mathbf{v}}_{\rm tx}) + \angle(\mathbf{v}_{\rm rx}, \hat{\mathbf{v}}_{\rm rx})$, where $\angle(\mathbf{a}, \mathbf{b})$ denotes the angle between two vectors $\mathbf{a}$ and $\mathbf{b}$.
    \item \textbf{Post-Calibration Received Power:} The average received power measured at the following $10$ evaluation points after applying the phase compensation based on the estimated errors. The angular coordinates $(\phi, \theta)$ of these $10$ evaluation points are fixed at $(10^\circ, 85^\circ)$, $(30^\circ, 105^\circ)$, $(50^\circ, 115^\circ)$, $(70^\circ, 75^\circ)$, $(90^\circ, 95^\circ)$, $(20^\circ, 90^\circ)$, $(40^\circ, 110^\circ)$, $(60^\circ, 80^\circ)$, $(80^\circ, 100^\circ)$, and $(25^\circ, 120^\circ)$. These ten evaluation points are broadly distributed across the target coverage area and intentionally placed at distinct angles separate from the calibration Rx points.
\end{itemize}

To comprehensively evaluate the performance of the proposed calibration scheme, we analyze the simulation results from the following three perspectives:
\begin{itemize}
    \item \textbf{Estimation Accuracy vs. Number of Measurements:} This demonstrates how the proposed method achieves high-precision calibration using a minimal number of measurements, focusing on the post-calibration received power and the residual estimation error.
    \item \textbf{Robustness against Initial Error Magnitude:} By varying the maximum initial error from $1.0^\circ$ to $20.0^\circ$, we demonstrate that the proposed method remains robust and effective regardless of the severity of the initial misalignment.
    \item \textbf{Robustness against Fading:} By varying the Rician $K$-factor from $0$~dB to $30$~dB, we evaluate the performance of the proposed method even in severe fading environments where the LoS component is weak.
\end{itemize}

\textbf{Baselines and Benchmarks} \\
To clarify the effectiveness and superiority of the proposed method, we compare its performance against the following baselines and benchmarks:
\begin{itemize}
    \item \textbf{Discrete Grid Search (DGS):} A straightforward exhaustive search approach formulated as a comparative baseline in this study. This method places discrete grid points (candidates) at a specified density around the assumed Tx and Rx locations. It generates IRS control patterns for every combination of transceiver grid points and exhaustively searches for the combination that maximizes the received power, outputting it as the optimal solution.
    \item \textbf{Uncalibrated:} A baseline representing a scenario where no calibration is performed. In this baseline, the IRS is controlled relying purely on the assumed design coordinates, which contain installation errors.
    \item \textbf{Ideal:} An ideal reference case, representing an environment where no installation errors exist, or the true physical coordinates are perfectly known to the system.
\end{itemize}

\subsection{Simulation Results}
\label{subsec:results}
\subsubsection{Relationship Between the Number of Measurements and Calibration Performance}
First, we investigate the relationship between the number of measurements required for calibration and the achieved performance in terms of estimation error and received power. In this evaluation, the Rician $K$-factor is set to $10$~dB, and the initial installation errors for both the Tx and Rx sides are randomly assigned within a maximum range of $10^\circ$.
\begin{figure}[t]
    \centering
    \includegraphics[width=1.0\hsize]{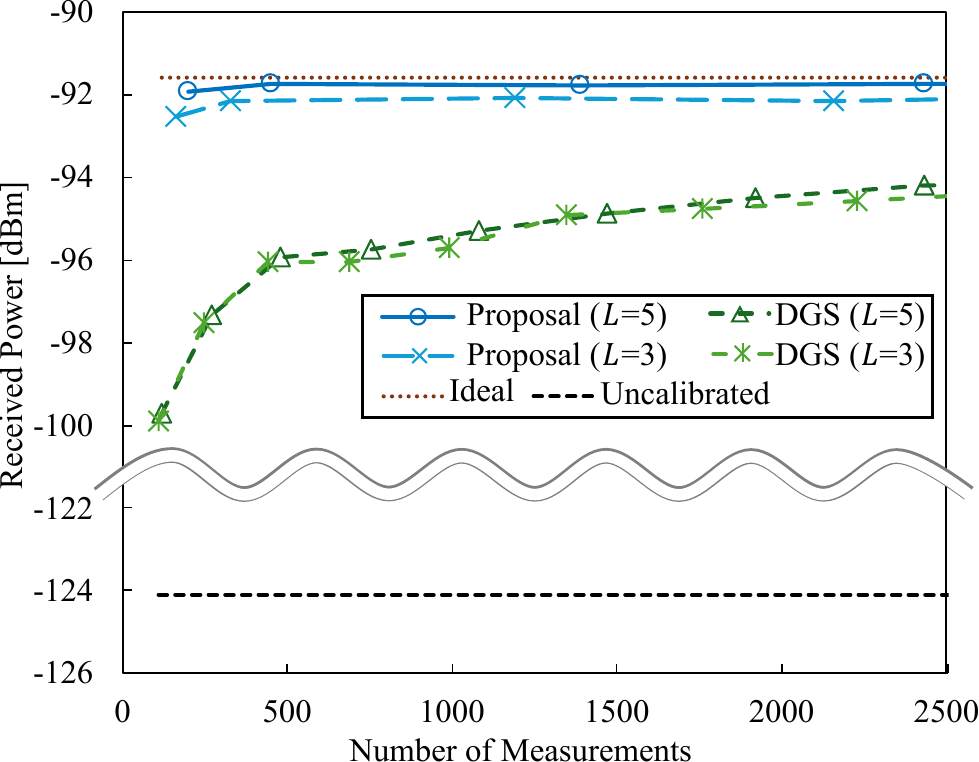}
    \caption{Received power versus the number of measurements.}
    \label{fig:Meas_P}
\end{figure}
\begin{figure}[t]
    \centering
    \includegraphics[width=1.0\hsize]{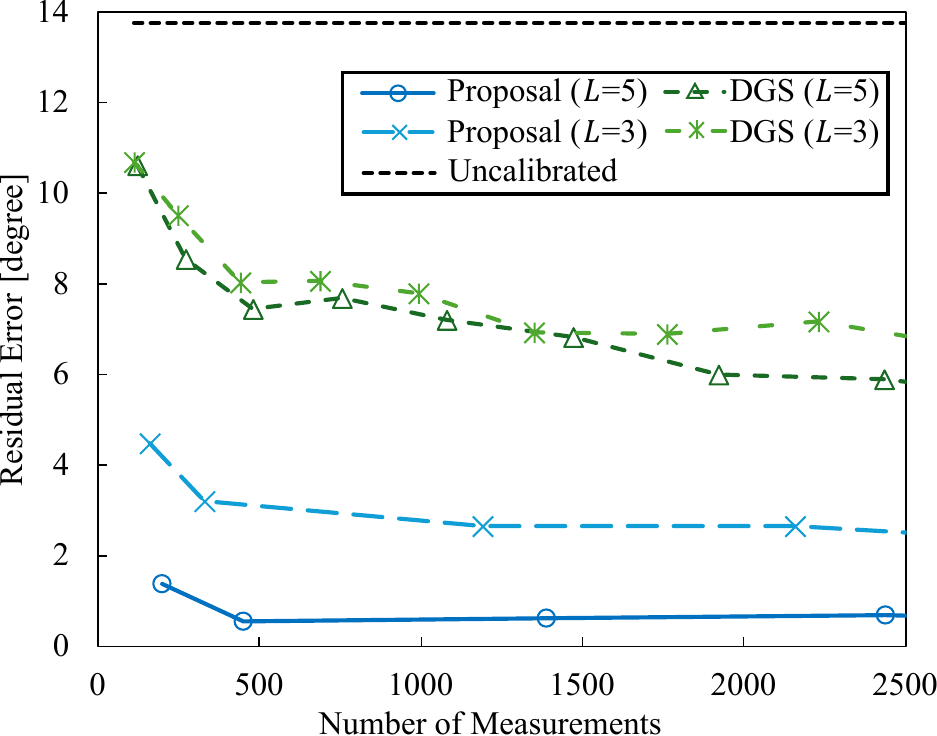}
    \caption{Residual error versus the number of measurements.}
    \label{fig:Meas_E}
\end{figure}
Prior to analyzing the simulation results, we mathematically define the total number of measurements for each scheme. Let $\theta_{\mathrm{m}}$ denote the search range bound, corresponding to the maximum initial error. The total number of measurements for the proposed scheme, $O_{\mathrm{p}}$, is defined as the sum of Step 1 (coarse search) and Steps 2 and 3 (fine off-grid estimation):
\begin{equation}
    O_{\mathrm{p}} = \left(\frac{2\theta_{\mathrm{m}}}{\Delta\theta_{\mathrm{s}}} + 1\right)^2 (1 + N_{\mathrm{c}}) + 2 L Q N_{\mathrm{sl}}.
\end{equation}
Conversely, the total number of measurements for the baseline DGS, $O_{\mathrm{d}}$, which relies on an exhaustive search over discrete Tx and Rx grids, each with a grid-point density $\rho$, is approximated by:
\begin{equation}
    O_{\mathrm{d}} = (\rho \theta_{\mathrm{m}}^2)^2 (1 + 0.05(L - 1)).
\end{equation}
These formulations indicate that while the proposed scheme scales quadratically $\mathcal{O}(\theta_{\mathrm{m}}^2)$ relative to the search range, DGS exhibits a quartic complexity $\mathcal{O}(\theta_{\mathrm{m}}^4)$. Note that since the required number of measurements is uniquely determined by these distinct complexity formulas for a given maximum initial error $\theta_m$, the plotted points on the horizontal axis in Figs.~\ref{fig:Meas_P} and~\ref{fig:Meas_E} naturally differ between the two methods, despite being evaluated under the identical set of error conditions. Based on these definitions, Figs.~\ref{fig:Meas_P} and~\ref{fig:Meas_E} illustrate the post-calibration received power and the residual estimation error, respectively, as functions of the number of measurements.

As shown in Fig.~\ref{fig:Meas_E}, in the uncalibrated scenario, a substantial error of approximately $13.8^\circ$ remains, causing the received power in Fig.~\ref{fig:Meas_P} to drop significantly to around $-124$~dBm. However, the simulation results confirm that the proposed scheme enables high-precision error identification with a small number of measurements. Specifically, even in an environment with large initial errors of up to $10^\circ$, the proposed three-step structure reliably captures the main lobe peak in Step 1 and seamlessly executes fine off-grid phase estimation in Steps 2 and 3.

For instance, with five Rx points ($L=5$), the proposed scheme reduces the final angular estimation error to within $2^\circ$ using merely about $200$ measurements. Furthermore, the post-calibration received power is only $0.3$~dB below that of the ideal case. It is also confirmed that increasing the number of Rx points from three ($L=3$) to five ($L=5$) strengthens the overdetermined system of simultaneous equations, leading to a significant improvement in estimation accuracy with only a marginal increase in the number of measurements.

In contrast, the baseline DGS fails to exhibit a substantial improvement in accuracy even when the number of evaluated grid points is increased to $2,500$. Due to the inherent bottleneck dictated by its grid resolution, the residual error for DGS plateaus at approximately $6^\circ$, and consequently, its received power remains below that achieved by the proposed scheme in the evaluated range.

\begin{figure}[t]
    \centering
    \includegraphics[width=1.0\hsize]{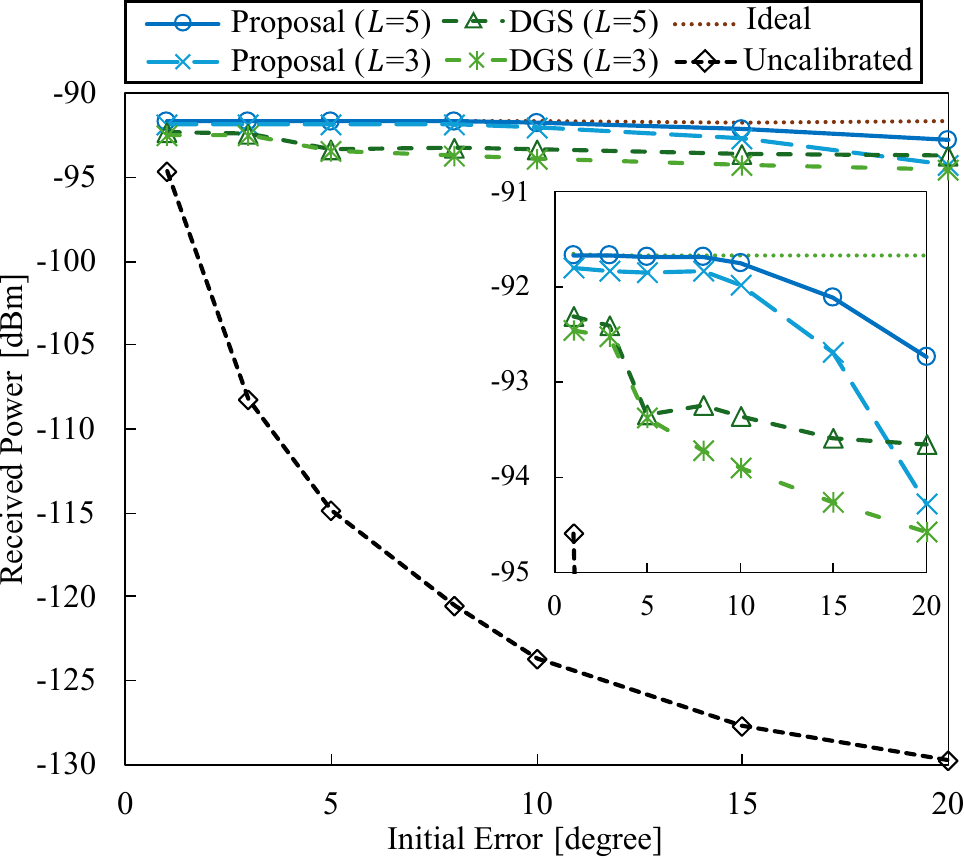}
    \caption{Received power versus maximum initial installation error.}
    \label{fig:Error_PW}
\end{figure}
\begin{figure}[t]
    \centering
    \includegraphics[width=1.0\hsize]{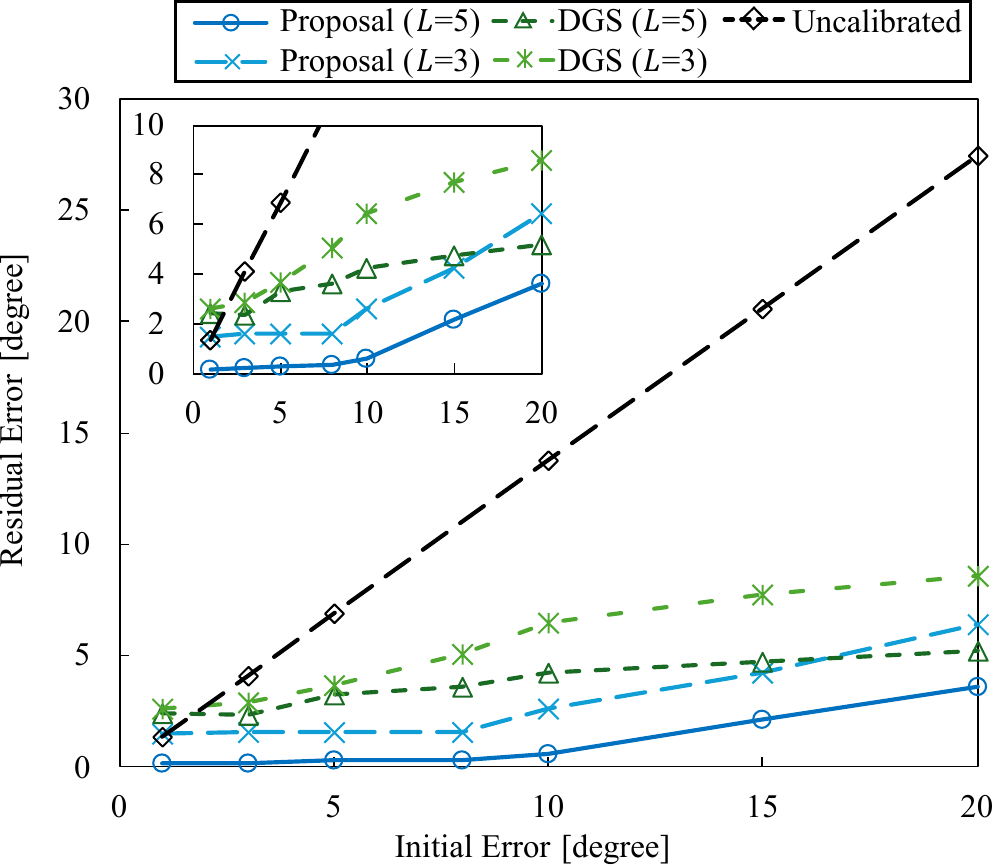}
    \caption{Residual error versus maximum initial installation error.}
    \label{fig:Error_EW}
\end{figure}
\begin{figure}[t]
    \centering
    \includegraphics[width=1.0\hsize]{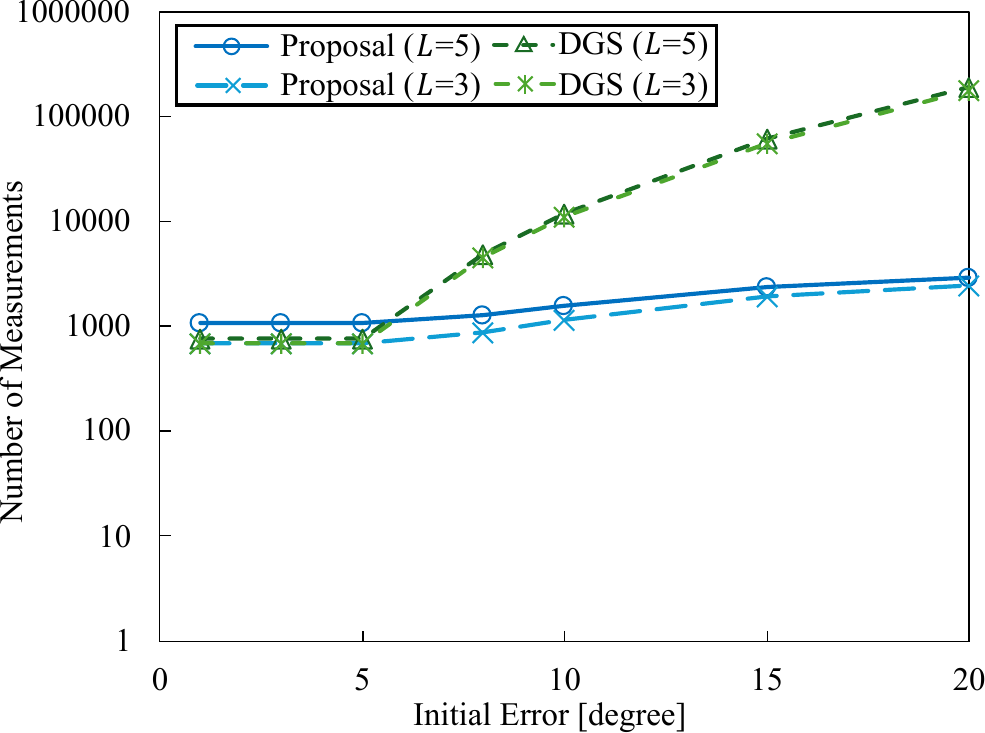}
    \caption{Number of measurements versus maximum initial installation error.}
    \label{fig:Error_M}
\end{figure}
\begin{figure}[t]
    \centering
    \includegraphics[width=1.0\hsize]{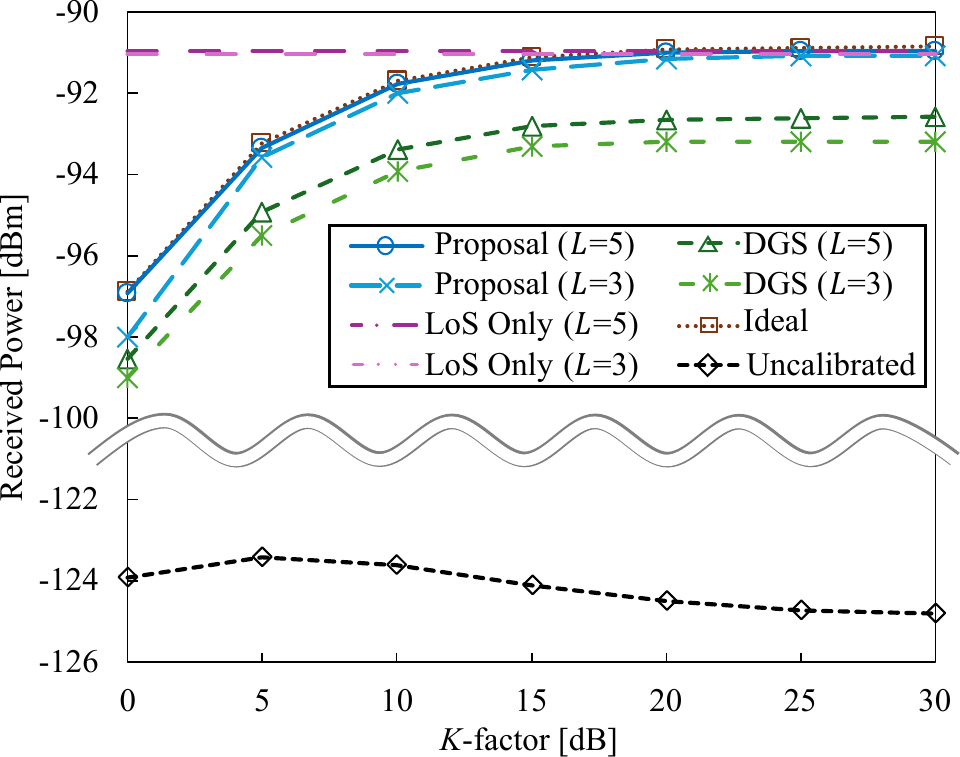}
    \caption{Received power versus fading strength.}
    \label{fig:Kfact_P}
\end{figure}
\subsubsection{Relationship Between Installation Error Magnitude and Calibration Performance}
Second, we comprehensively investigate the impact of the initial installation error magnitude (ranging from $1.0^\circ$ to $20.0^\circ$) on both calibration performance and the number of measurements. In this evaluation, the Rician $K$-factor is maintained at $10$~dB, and the search range in Step 1 of the proposed scheme is dynamically set to $\max(5.0^\circ, \text{maximum initial error})$. 

First, as shown in Fig.~\ref{fig:Error_PW}, in the uncalibrated scenario, the received power degrades significantly with the increase in the initial error, dropping to approximately $-130$~dBm at an error of $20^\circ$. Conversely, the application of both the proposed scheme and DGS yields substantial power recovery. Observing the residual error in Fig.~\ref{fig:Error_EW}, the proposed scheme with five Rx points ($L=5$) effectively suppresses residual errors to less than $1^\circ$ across a wide range of error values. Consequently, as seen in Fig.~\ref{fig:Error_PW}, it maintains a received power almost identical to the Ideal bound. However, as the initial error exceeds $15^\circ$, the proposed scheme with $L=3$ experiences a sharp increase in residual error (reaching approximately $6.5^\circ$ at $20^\circ$) and a noticeable drop in received power to approximately $-94.3$~dBm. This specific degradation is attributed to the erroneous detection of false peaks caused by fading within the excessively expanded search space.

Next, we evaluate the cost of achieving this high-precision calibration from the perspective of the required number of measurements, as depicted in Fig.~\ref{fig:Error_M} on a logarithmic scale. The baseline DGS suffers from a rapid expansion of its search space once the initial error exceeds $5^\circ$, requiring more than $100,000$ measurements at a $20^\circ$ error. In stark contrast, the proposed scheme exhibits a moderate increase in measurement count, remaining at approximately $2,000$–$3,000$ measurements even as the error grows. This favorable scaling results from combining the one-dimensional coarse sweep via beam defocusing with the Sinc-curve fitting technique.

It is worth noting in Fig.~\ref{fig:Error_M} that in environments with relatively small initial errors (within $5^\circ$), the measurement count of DGS temporarily falls below that of the proposed scheme due to the lower bound constraint ($5^\circ$) applied to the search range in Step 1. Nevertheless, considering the residual error more than an order of magnitude lower achieved by the proposed scheme in this low-error regime (see Fig.~\ref{fig:Error_EW}), along with its significant reduction in the number of measurements in high-error regimes, the practical advantages and robustness of the proposed scheme are established.

\begin{figure}[t]
    \centering
    \includegraphics[width=1.0\hsize]{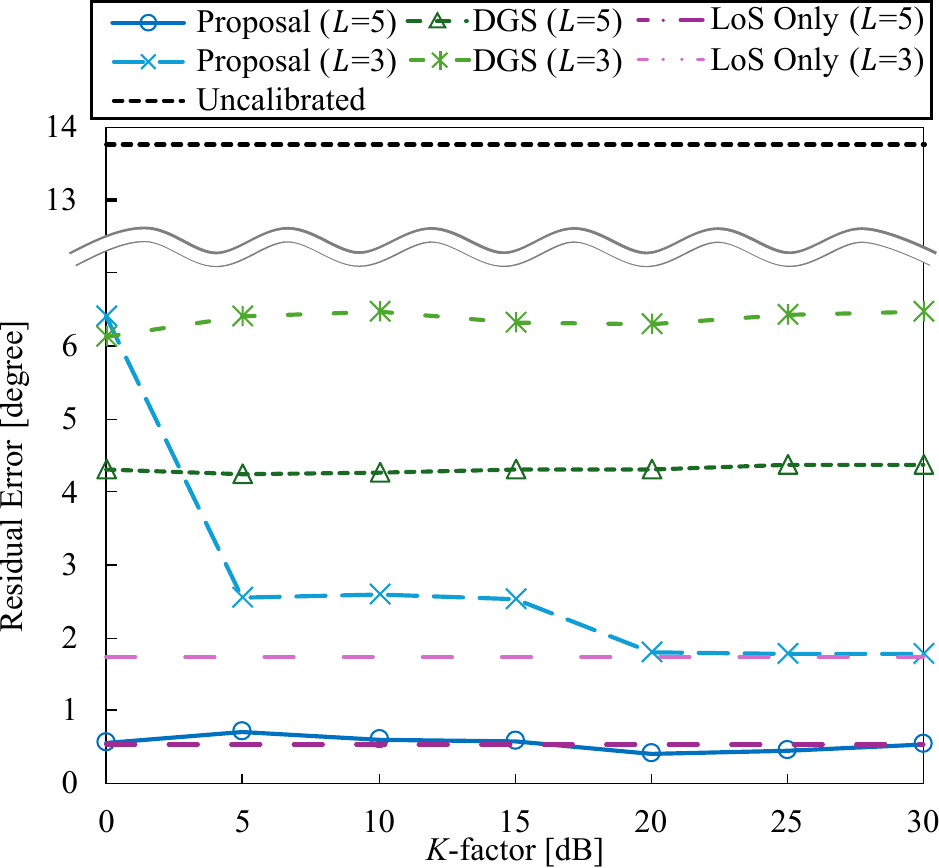}
    \caption{Residual error versus fading strength.}
    \label{fig:Kfact_E}
\end{figure}

\subsubsection{Relationship Between LoS Component Strength and Calibration Performance}
Finally, we investigate the impact of the LoS component strength on the estimation accuracy and received power. In this evaluation, the maximum initial installation error is fixed at $10^\circ$. Figs.~\ref{fig:Kfact_P} and~\ref{fig:Kfact_E} illustrate the received power and the residual error, respectively, as functions of the $K$-factor.

As shown in Fig.~\ref{fig:Kfact_E}, by securing a sufficient number of Rx points ($L=5$), the proposed scheme maintains the residual error at approximately $0.5^\circ$ across a wide range of $K$-factors. Consequently, as depicted in Fig.~\ref{fig:Kfact_P}, it achieves a received power nearly identical to the Ideal bound and the LoS only scenario. This confirms that the proposed scheme exhibits robustness even in environments with a significantly attenuated LoS component. In contrast, the baseline DGS, which relies on a simple heuristic of searching for the peak power on discrete grids, shows no significant variation in estimation accuracy against the fluctuation of the $K$-factor in Fig.~\ref{fig:Kfact_E}, consistently leaving a constant residual error (approximately $4.3^\circ$ for $L=5$ and $6.2^\circ$ for $L=3$).

A particularly noteworthy phenomenon is observed in the most severe fading environment where the random scattering component and the LoS component are in a 1:1 ratio ($K=0$~dB). In Fig.~\ref{fig:Kfact_E}, while the proposed scheme with $L=3$ suffers from a degraded residual error of approximately $6.5^\circ$, the proposed scheme with $L=5$ sustains a highly accurate estimation (near $0.5^\circ$). One possible explanation is that the overdetermined system with $L=5$ averages out spurious local power fluctuations more effectively. Further analysis is required to verify this interpretation.

\section{Conclusion}
\label{section:Conclusion}
In this paper, we proposed a three-step hierarchical calibration framework to mitigate the severe power loss caused by physical installation errors in IRS-assisted systems. By integrating beam defocusing for coarse search, Sinc-curve fitting for off-grid phase extraction, and simultaneous equations to decouple composite angular errors, our approach accurately identifies azimuth and elevation offsets using only a small number of received power measurements. This enables the restoration of passive beamforming gains entirely through software-based phase compensation, without requiring mechanical readjustment of the installed IRS.

Simulation results demonstrated that the proposed scheme significantly reduces measurement overhead while maintaining high estimation accuracy and robustness against severe fading environments, outperforming DGS in the evaluated scenarios while maintaining high accuracy over a wide range of initial error magnitudes.

Future work includes the following three directions: (1) extending the theoretical framework to account for near-field spherical wave characteristics; (2) deriving optimal Rx placement strategies to guarantee estimation stability; and (3) dynamically optimizing the beamwidth and sweep step sizes to compensate for geometric beam distortion at large reflection angles, thereby further minimizing calibration overhead.

\bibliographystyle{IEEEtran}
\bibliography{reference} 

\begin{IEEEbiography}
[{\includegraphics[width=1 in,height=1.25 in,clip,keepaspectratio]{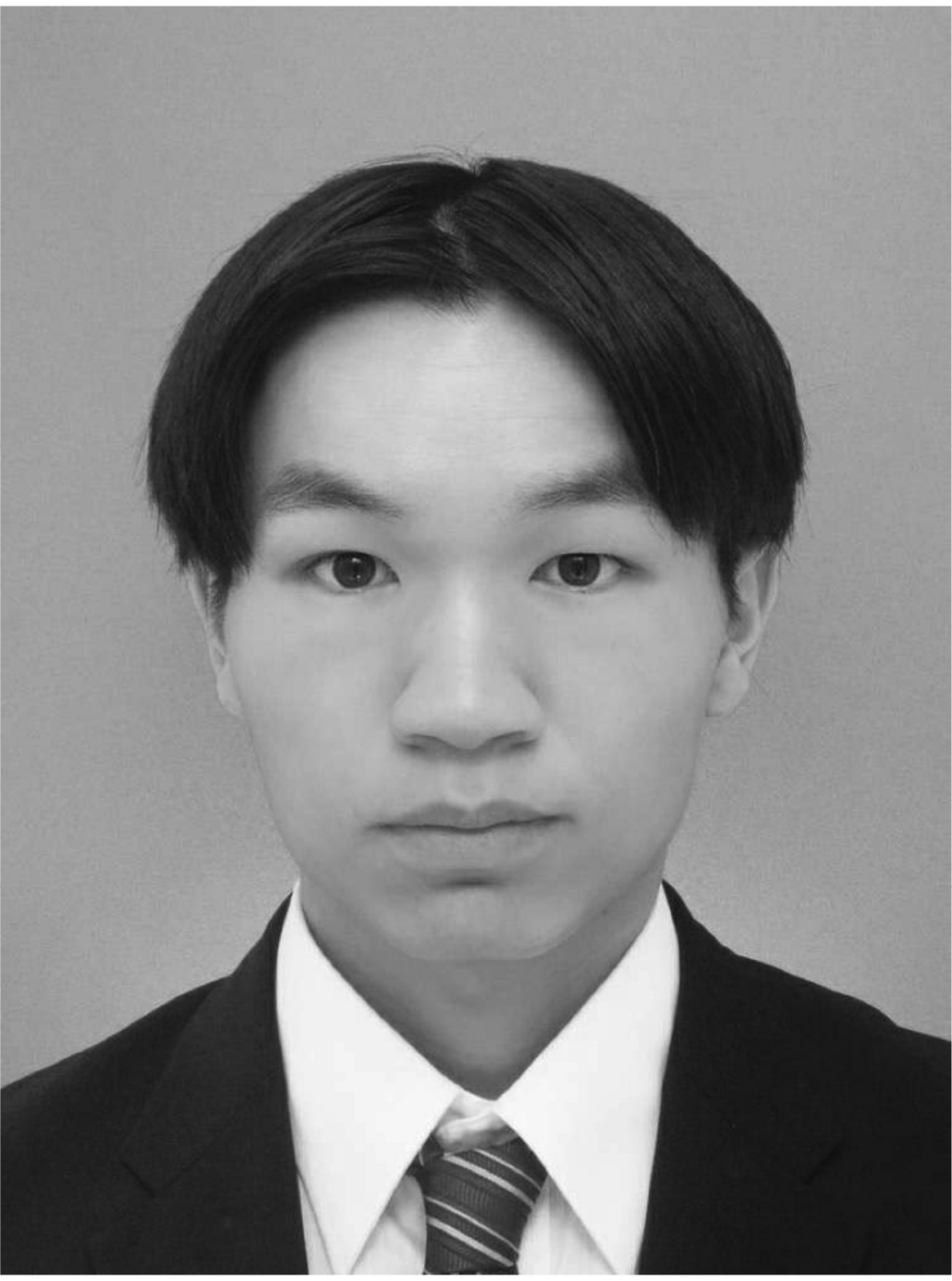}}]{Ryuto Kamikawana}
(GSM'25) obtained his B.E. degree in Information Engineering from Tohoku University, Sendai, Japan, in 2025. He is currently pursuing his M.S. degree at the Graduate School of Information Sciences (GSIS) at Tohoku University. His research interests include wireless communication networks and intelligent reflecting surfaces. He is a graduate student member of the IEEE.
\end{IEEEbiography}

\begin{IEEEbiography}[{\includegraphics[width=1in,height=1.25in,clip,keepaspectratio]{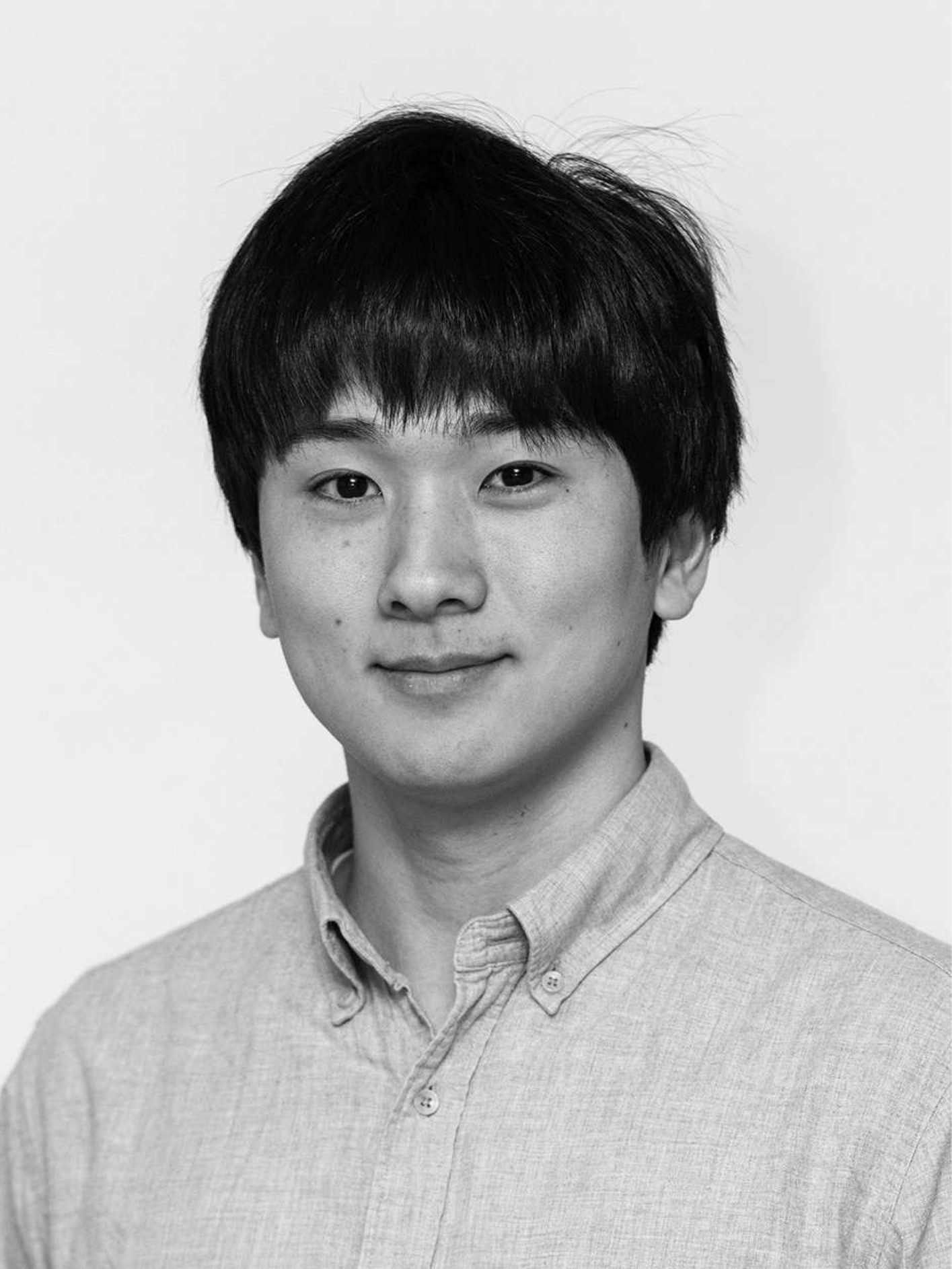}}]
{Hiroaki Hashida}
(M’24) is an Assistant Professor at the Frontier Research Institute for Interdisciplinary Sciences, Tohoku University, Japan. He received his Ph.D. in 2024 from Tohoku University, Sendai, Japan. He received the Presidential Award for Outstanding Students and the Ikushi Prize from the Japan Society for the Promotion of Science in 2024. His research interests include wireless communication networks and intelligent surface-aided wireless communication systems. He is a member of IEEE and the Institute of Electronics, Information and Communication Engineers.
\end{IEEEbiography}

\begin{IEEEbiography}[{\includegraphics[width=1in,height=1.25in,clip,keepaspectratio]{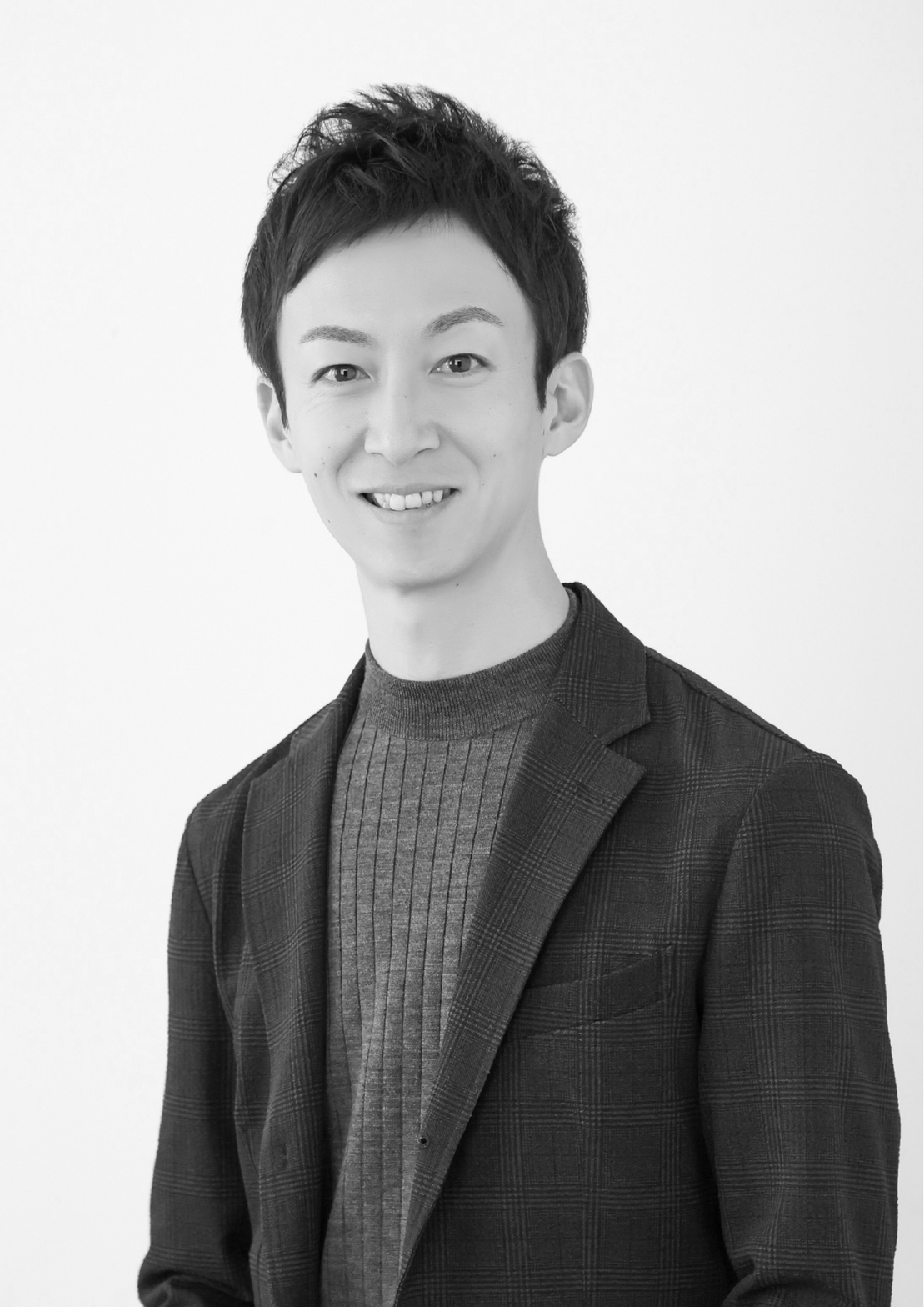}}]{Yuichi Kawamoto}
(SM’25) obtained his M.S. and Ph.D. in Information Science from Tohoku University, Sendai, Japan, in 2013 and 2016, respectively. He is a Full Professor with the Graduate School of Information Sciences at Tohoku University. He has published more than 70 peer-reviewed papers, including several high-quality publications in prestigious IEEE journals and conferences. His research interests cover a wide range of areas, including satellite communications, unmanned aircraft system networks, wireless and mobile networks, ad hoc and sensor networks, green networking, and network security. Dr. Kawamoto has received the Best Paper Awards at many international conferences, including IEEE flagship events. He is a member of the Institute of Electronics, Information, and Communication Engineers.
\end{IEEEbiography}

\begin{IEEEbiography}[{\includegraphics[width=1in,height=1.25in,clip,keepaspectratio]{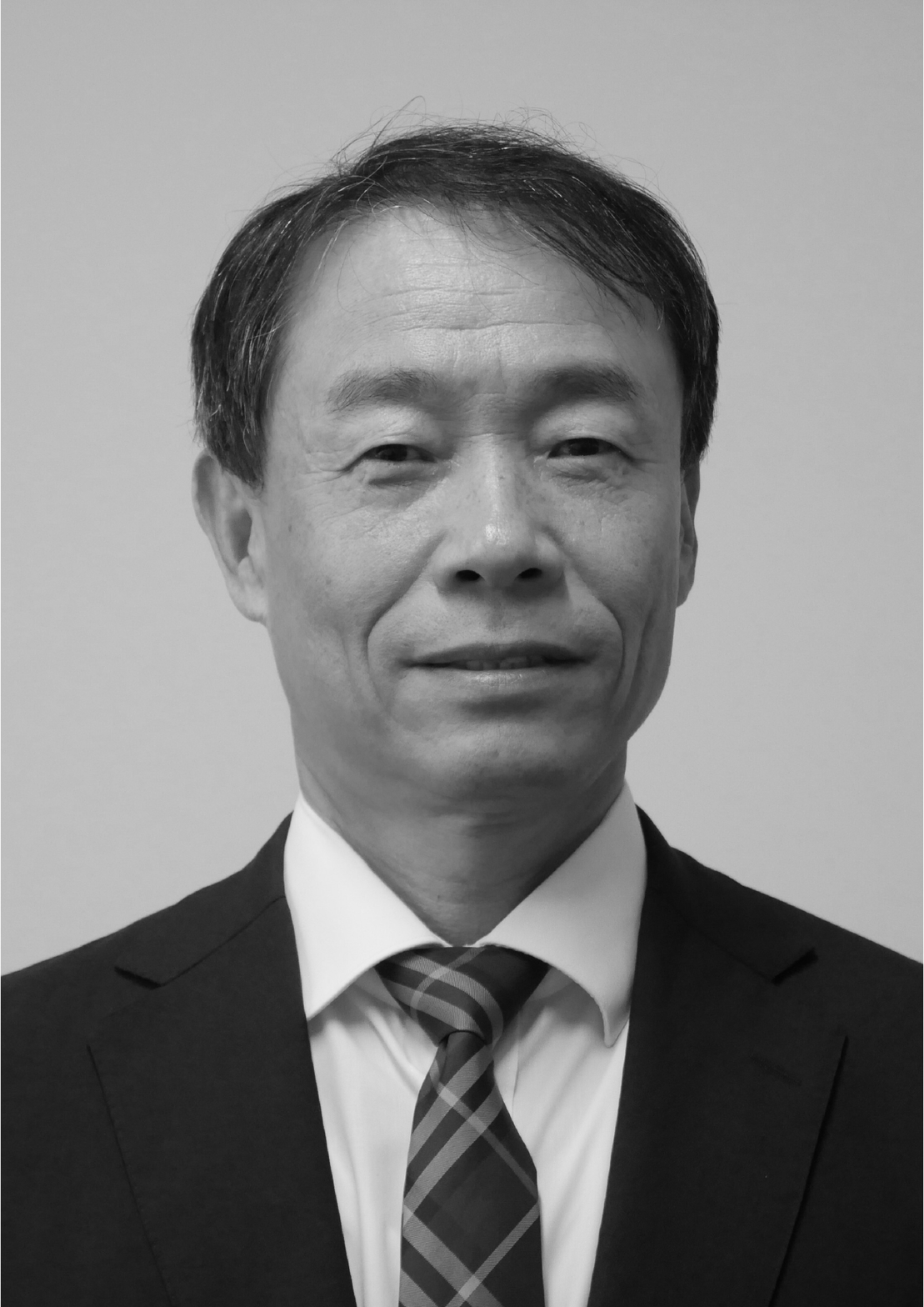}}]{Nei Kato}
(F'13) is a Distinguished Professor with the Graduate School of Information Sciences, Tohoku University. He served as the Dean of Graduate School of Information Sciences from 2021 to 2025. His research areas include computer networking, wireless mobile communications, satellite communications, ad hoc \& sensor \& mesh networks, UAV networks, AI, IoT, and Big Data. He is the Editor-in-Chief of IEEE Internet of Things Journal, the Vice President for publication, IEEE Communications Society. He is a Clarivate Analytics Highly Cited Researcher, a Fellow of the Engineering Academy of Japan, a Fellow of IEEE, and a Fellow of IEICE.
\end{IEEEbiography}

\begin{IEEEbiography}[{\includegraphics[width=1in,height=1.25in,clip,keepaspectratio]{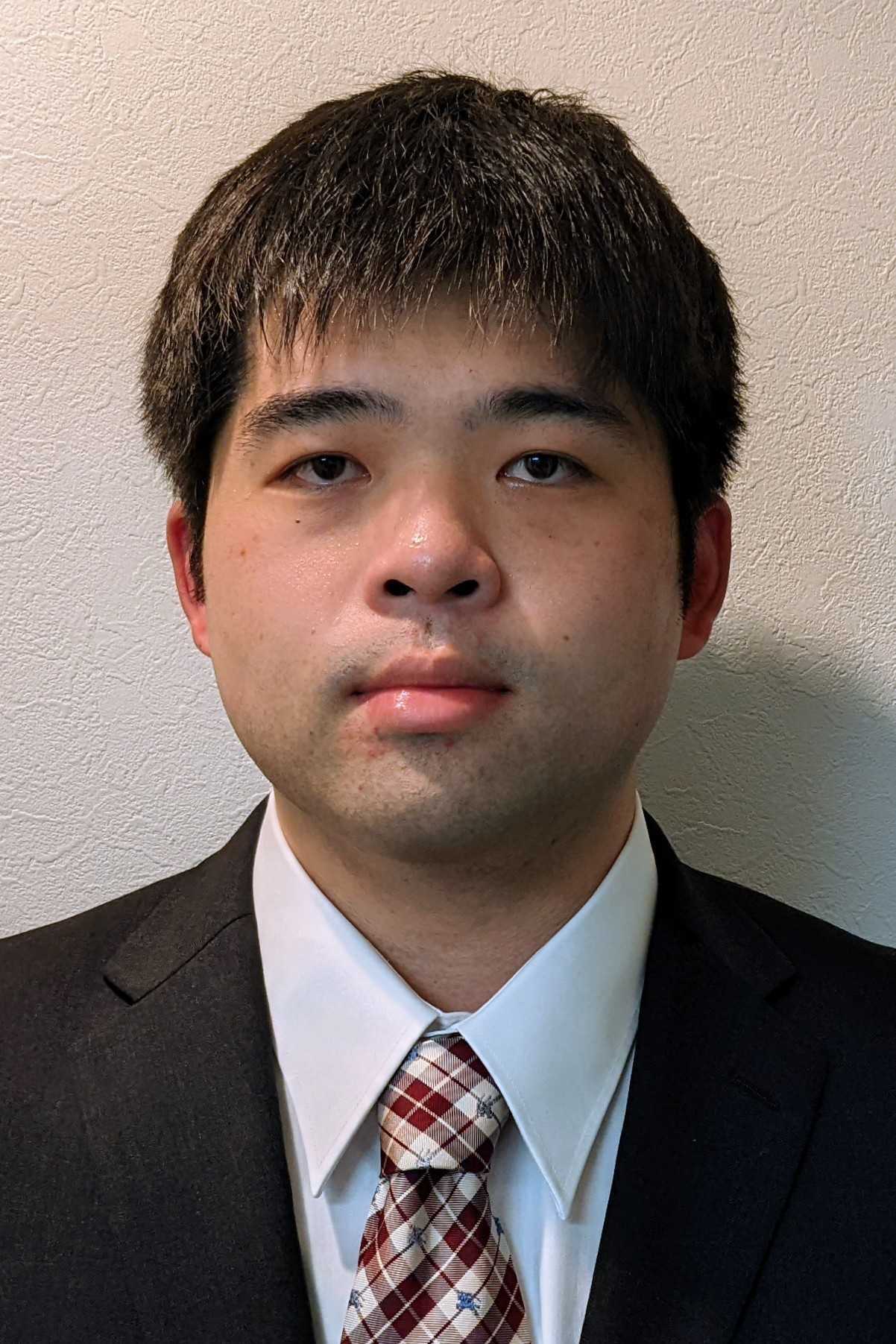}}]{Shuto Fukue}
(M'19, IEEE) received the B.Eng. degree in electrical and electronic engineering, and the M.Eng. degree in advanced electrical, electronic, and computer systems from Ritsumeikan University’ Kyoto, Japan, in 2018 and 2020, respectively, and the Ph.D. degree in information science and engineering from The University of Electro-Communications, Tokyo, Japan, in 2023. After graduation, he joined KDDI Corporation as a Staff Member. He is currently with KDDI Research, Inc. His research interests include wireless communications and signal processing.
\end{IEEEbiography}

\begin{IEEEbiography}[{\includegraphics[width=1in,height=1.25in,clip,keepaspectratio]{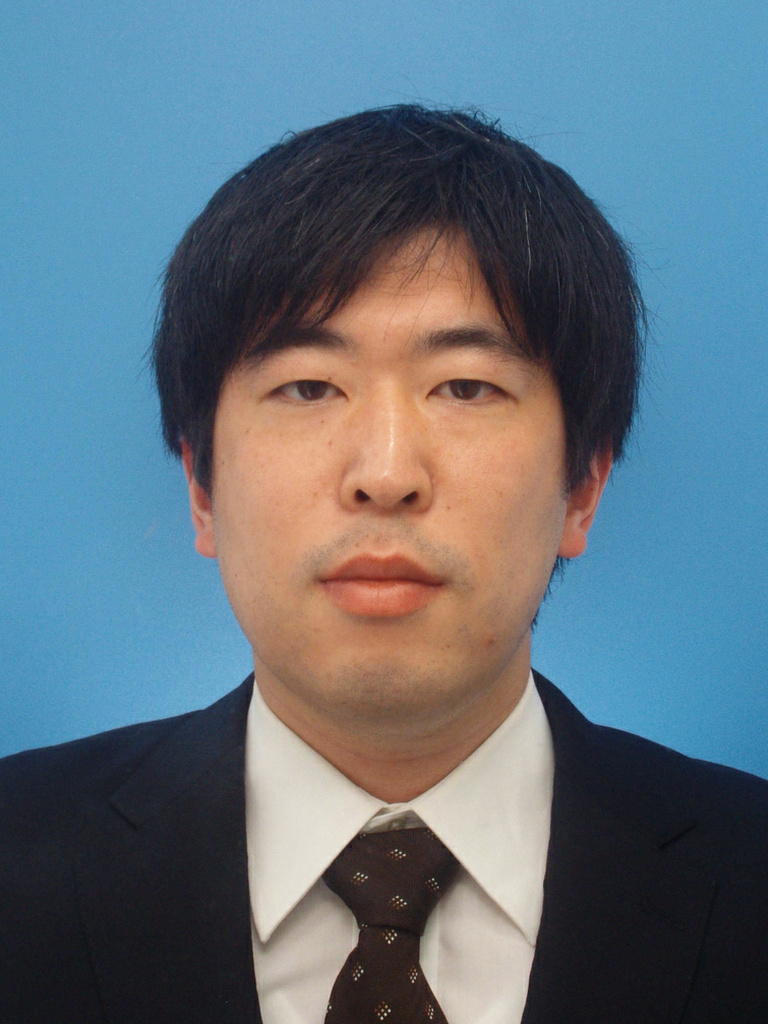}}]{Kenta Ito}(M'21) received the B.E. degree in electrical engineering from Toyama University, Japan, in 2019, and the M.E. and Ph.D. degrees in communication engineering from The University of Osaka, Japan, in 2021 and 2025, respectively.
\end{IEEEbiography}

\begin{IEEEbiography}[{\includegraphics[width=1in,height=1.25in,clip,keepaspectratio]{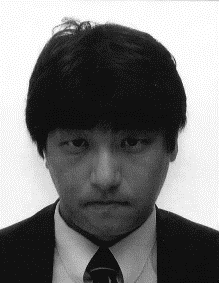}}]{Hiromi Matsuno} received B. E, M. E. and PhD degrees from Yokohama National University, Japan in 2005, 2007, and 2010, respectively. After joining KDDI R\&D Laboratories (currently KDDI Research, Inc.) in 2010, he engaged in R\&D in the field of base station antennas for 4G and 5G mobile communication systems. In 2015, he joined Advanced Telecommunication Research Institute International (ATR), where he was engaged in dynamic spectrum sharing and localization. In 2018, he joined KDDI Research, Inc. He is currently involved in research and development of reconfigurable intelligent surfaces and antennas for beyond 5G/6G mobile communication systems. He received the Meritorious Award on Radio from the Association of Radio Industries and Businesses (ARIB) in 2021.
\end{IEEEbiography}

\begin{IEEEbiography}[{\includegraphics[width=1in,height=1.25in,clip,keepaspectratio]{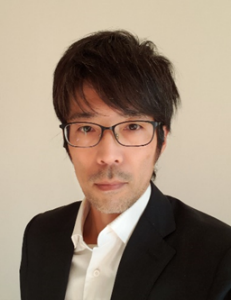}}]{Yoshiaki Amano} received the B.E. and M.E. degrees in electrical and electronic engineering from Nagoya University, Aichi, Japan, in 1995 and 1999, respectively. He joined the KDD Corp. (currently KDDI Corp.) in 1999, where he was involved in research and development on the CDMA cellular system, smart antennas, and wireless performance evaluation and improvement of mobile terminals. He also worked in the Energy Business Planning Division at KDDI Corp. to launch the electric power retail business from 2015 to 2018. Since 2018 he has been researched and developed dynamic spectrum sharing systems and intelligent reflecting surfaces at KDDI Research, Inc., and has led research on wireless communication systems and radio access networks for Beyond 5G/6G. He received the Young Researcher’s Award from IEICE and the Meritorious Award in Radio from the Association of Radio Industries and Businesses in 2005 and 2011, respectively.
\end{IEEEbiography}

\end{document}